\pdfoutput=1
\documentclass[journal,twocolumn,10pt,a4paper]{IEEEtran}

\usepackage[utf8]{inputenc}
\usepackage[T1]{fontenc}
\usepackage{amsmath,amssymb,amsfonts}
\usepackage{newtxtext}
\usepackage[noamssymbols]{newtxmath}
\usepackage{graphicx}
\graphicspath{{figures/}{./}}
\usepackage{booktabs}
\usepackage{tabularx}
\usepackage{cite}
\usepackage{url}
\usepackage{microtype}
\usepackage[hypertexnames=false]{hyperref}
\usepackage{placeins}

\hypersetup{
    colorlinks=true,
    linkcolor=blue,
    citecolor=blue,
    urlcolor=blue
}

\makeatletter
\def\abstract{\normalfont
    \if@twocolumn
      \@IEEEabskeysecsize{\bfseries\textit{\abstractname}---}\relax
    \else
      \bgroup\par\addvspace{0.5\baselineskip}\centering\vspace{-1.78ex}\@IEEEabskeysecsize\textbf{\abstractname}\par\addvspace{0.5\baselineskip}\egroup\quotation\@IEEEabskeysecsize
    \fi\@IEEEgobbleleadPARNLSP}
\def\IEEEkeywords{\normalfont
    \if@twocolumn
      \@IEEEabskeysecsize{\bfseries\textit{\IEEEkeywordsname}---}\relax
    \else
      \bgroup\par\addvspace{0.5\baselineskip}\centering\@IEEEabskeysecsize\textbf{\IEEEkeywordsname}\par\addvspace{0.5\baselineskip}\egroup\quotation\@IEEEabskeysecsize
    \fi\@IEEEgobbleleadPARNLSP}
\def\section{\@startsection{section}{1}{\z@}{3.0ex plus 1.5ex minus 1.5ex}%
{0.7ex plus 1ex minus 0ex}{\normalfont\normalsize\centering\bfseries\scshape}}%
\def\subsection{\@startsection{subsection}{2}{\z@}{3.5ex plus 1.5ex minus 1.5ex}%
{0.7ex plus .5ex minus 0ex}{\normalfont\normalsize\bfseries\itshape}}%
\def\subsubsection{\@startsection{subsubsection}{3}{\parindent}{0ex plus 0.1ex minus 0.1ex}%
{0ex}{\normalfont\normalsize\bfseries\itshape}}%
\makeatother

\begin{document}
\bstctlcite{IEEEexample:BSTcontrol}
\raggedbottom

\renewcommand{\topfraction}{0.95}
\renewcommand{\bottomfraction}{0.95}
\renewcommand{\textfraction}{0.05}
\renewcommand{\floatpagefraction}{0.85}
\setcounter{totalnumber}{10}
\setcounter{topnumber}{8}
\setcounter{bottomnumber}{8}

\title{Multi-Period Portfolio Optimization via Spatio-Temporal Graph Attention Networks for Tactical Wealth Accumulation}

\author{Supriadi\\
\vspace{3pt}
\normalsize \texttt{supriadi@coconut.or.id}
}

\maketitle

\begin{abstract}
Conventional graph-enhanced and hierarchical portfolio optimizers operate primarily in a myopic, single-period, self-financing setting that ignores ongoing investor cash inflows, remaining investment horizons, and trajectory-level wealth targets. Consequently, strategies optimized solely for next-period variance or Sharpe ratios frequently suffer compounding drag during sustained bull cycles or severe sequence-of-returns vulnerability near terminal accumulation horizons. In this paper, intersecting computer science with complex economic ecosystems, we propose Multi-Period Spatio-Temporal Graph Attention Networks with Nested Clustered Optimization (Multi-Period ST-GAT-NCO) for data-driven tactical wealth accumulation across traditional banking-linked rate/credit channels, global capital markets, and decentralized cryptocurrency networks over non-self-financing trajectories. To ensure strict non-anticipative temporal integrity across multi-frequency market data, we construct a local Medallion Financial Data Lakehouse (Bronze, Silver, and Gold Apache Parquet layers) covering 13 global asset classes and macroeconomic regime benchmarks from January 2018 to December 2025. At each monthly rebalance epoch, the framework trains a causal ST-GAT encoder on point-in-time Gold feature tensors to infer latent spatial asset embeddings, forward expected returns, and modulated downside semi-covariances. These representations feed a state-dependent, two-stage NCO allocator governed by the investor's wealth funding ratio, remaining horizon glidepath, macroeconomic VIX stress gate, asymmetric target-shortfall penalty, and post-inflow routing anchor. Evaluated across a 72-month strictly walk-forward out-of-sample horizon (January 2020 to December 2025) with \$10,000 initial capital and \$500 monthly contributions net of 10~bps transaction costs, Multi-Period ST-GAT-NCO attains a baseline terminal wealth of \$73,001.68 (1.587$\times$ contributed capital), 12.55\% annualized internal rate of return (IRR), 12.06\% time-weighted CAGR, and 0.83 excess Sharpe ratio, with five-seed robustness averaging \$73,509.25 $\pm$ \$1,161.27 terminal wealth and 0.87 $\pm$ 0.05 Sharpe. This outperforms Equal-Weight (\$68,999.17, 11.01\% IRR, 0.77 Sharpe), 60/40 Balanced (\$65,737.81, 9.69\% IRR, 0.58 Sharpe), and the myopic single-period ST-GAT-NCO ablation (\$65,974.35, 9.79\% IRR, 0.69 Sharpe), while lowering maximum drawdown from $-22.40\%$ to $-18.70\%$ and reducing Ulcer Index pain by 35.9\%. Robustness checks across lump-sum, step-up dollar-cost averaging, and 37 overlapping 36-month rolling horizons confirm more than double the empirical goal attainment probability (43.2\%, 16/37 windows vs. 18.9\%, 7/37) and a 62.4\% reduction in unconditional expected shortfall relative to myopic graph allocation. Ultimately, these findings underscore a broader fiduciary lesson for automated investing: patient state-aware risk stewardship, constructive deployment of ongoing savings, and strict non-anticipative integrity serve real human accumulation goals more reliably than either myopic return chasing or overly timid variance minimization.
\end{abstract}


\section{Introduction}

Portfolio construction in institutional and automated wealth management is fundamentally a sequential, multi-period decision problem rather than a sequence of isolated single-period bets~\cite{boyd2017multi, das2019dynamic, das2021dynamic}. Real-world wealth accumulators, including sovereign accumulation mandates, pension funds, and modern digital advisory platforms, do not manage static, self-financing endowments~\cite{phoon2017robo, reher2024robo, namyslo2025state}. Instead, capital evolves dynamically through periodic external cash inflows, compounding market returns, proportional execution slippage, and time-varying tolerance for terminal shortfall as the investment horizon shrinks~\cite{forsyth2021optimal, idzorek2025net, broda2026dynamic}. Ignoring these multi-period state variables induces two complementary failure modes: excessive conservatism early in the horizon that produces compounding drag relative to long-term accumulation benchmarks, and unhedged equity concentration late in the horizon that exposes accumulated wealth to severe sequence-of-returns drawdowns~\cite{vanstaden2020surprising, wu2023nonconvex, baeuerle2025relative}. Beyond quantitative metrics, this failure carries a direct human stewardship cost: automated portfolios govern real savings built from disciplined foregone consumption, obligating algorithms to balance patient growth against late-horizon ruin and wasteful trading churn rather than optimizing abstract one-step variance. More broadly, addressing these sequential trade-offs places modern wealth management squarely at the intersection of computer science and complex economic ecosystems, demanding data-driven quantitative models capable of integrating traditional banking and sovereign liquidity channels, global capital markets, and decentralized cryptocurrency networks within one coherent architecture.

Simultaneously, the underlying cross-asset dependence structure exhibits non-linear regime transitions and asymmetric downside contagion that invalidate stationary Gaussian covariance assumptions~\cite{lopez2018advances, lopez2020machine, marti2021review}. Hierarchical clustering methods such as Hierarchical Risk Parity (HRP)~\cite{raffinot2017hierarchical, dekovic2025hierarchical} and Nested Clustered Optimization (NCO)~\cite{garciamedina2025high, garciamedina2024rmt, salasmolina2025empirical} mitigate Markowitz covariance inversion instability by decoupling intra-cluster diversification from inter-cluster capital budgeting. Recent advances in financial deep graph learning further demonstrate that Graph Attention Networks (GAT)~\cite{velickovic2018graph} and Spatio-Temporal Graph Neural Networks (ST-GNNs)~\cite{yu2018spatio, wu2019graph, corradini2025systematic} capture latent, time-varying inter-asset spillovers more effectively than static Pearson correlation trees~\cite{cao2022ai, sutiene2024enhancing, wei2025fstgat, zhang2025graph}.

In prior foundational work~\cite{supriadi2026stgat}, we introduced Dynamic Spatio-Temporal Graph Attention Networks with Nested Clustered Optimization (ST-GAT-NCO), establishing that causal 1D convolutions paired with multi-head graph attention produce non-Euclidean angular embeddings capable of guiding downside NCO portfolios. However, the framework in~\cite{supriadi2026stgat}, alongside most existing GNN portfolio models~\cite{ekmekcioglu2023graph, sun2022deep, uddin2023attention, huang2025deep}, remains strictly single-period and myopic. At each month $t$, the myopic allocator optimizes solely over one-step-ahead empirical downside semi-variance, remaining blind to the investor's current wealth funding ratio $\rho_t$, remaining horizon fraction $\tau_t$, incoming reinvestment capital $C_t$, and trajectory shortfall risk.

To address these gaps, this study investigates three explicit research questions:
\begin{itemize}
\item RQ1: Does conditioning two-stage ST-GAT-NCO on investor wealth state ($\rho_t$, $\tau_t$, $C_t$) and dual-horizon causal expectations improve net multi-period terminal wealth, money-weighted IRR, and rolling goal attainment relative to myopic single-period ST-GAT-NCO~\cite{supriadi2026stgat} and classical benchmarks?
\item RQ2: What are the marginal empirical contributions and trade-offs of individual framework modules (ST-GAT neural risk-return signals, horizon glidepaths, shortfall control, and post-inflow turnover anchors) across varying random initializations and cash-flow schedules?
\item RQ3: How do asset-class allocations and state-control parameters dynamically adapt across contrasting macroeconomic regimes (the 2020 liquidity shock, 2022 monetary tightening, and 2023--2025 disinflation expansion) when ingested strictly point-in-time via a Medallion Data Lakehouse?
\end{itemize}

Correspondingly, our framework delivers four core contributions:
\begin{enumerate}
\item Point-in-Time Medallion Financial Data Lakehouse: To prevent lookahead contamination across heterogeneous daily prices, monthly ETF/crypto returns, and macroeconomic indicators, we architect a reproducible Bronze, Silver, and Gold Apache Parquet Data Lakehouse~\cite{armbrust2020delta, hai2023data, schneider2024lakehouse} strictly scoped to 2018--2025 (96 months) with predicate-pushdown non-anticipative queries.
\item State-Dependent Multi-Period NCO Formulation: We extend~\cite{supriadi2026stgat} from myopic risk minimization to a Bellman-inspired state-dependent two-stage NCO objective incorporating forward ST-GAT downside risk modulation, dual-horizon causal expected returns, an asymmetric shortfall penalty relative to required accumulation return, and a horizon-aware terminal cash-floor glidepath.
\item Inflow-Aware Reinvestment Routing: We embed a post-inflow drifted anchor into Stage-2 optimization and projection steps, curbing excessive liquidations relative to unregularized multi-period rotation so monthly contributions absorb drift efficiently.
\item Multi-Seed, Ablation, and Bootstrap Empirical Audit: Beyond 72-month walk-forward backtesting (January 2020 to December 2025) across 13 global assets, we validate stability across five random ST-GAT seeds, isolate each component via modular ablation, test moving-block bootstrap significance, and evaluate 37 overlapping 36-month horizons.
\end{enumerate}

The remainder of this paper is organized as follows. Section~II synthesizes recent 2017--2026 literature across multi-period allocation, goals-based wealth management, hierarchical risk methods, financial ST-GNNs, and lakehouse engineering. Section~III details the Medallion Data Lakehouse, the 13-asset cross-ecosystem universe, and the causal downside correlation graph. Section~IV derives the mathematical architecture of Multi-Period ST-GAT-NCO. Section~V presents and interprets all empirical tables (Tables~I--XII) and standalone figures (Figs.~1--17). Section~VI concludes with broader wealth-stewardship takeaways and methodological limitations, while Section~VII states formal research declarations.

\section{Related Work}

\subsection{Multi-Period Portfolio Optimization and Dynamic Control}
Classical single-period mean-variance formulations ignore path-dependent transaction friction, horizon decay, and intertemporal hedging demand. Boyd et al.~\cite{boyd2017multi} formalized multi-period trading as a convex model predictive control problem incorporating linear and quadratic execution costs over rolling planning horizons. Subsequent operational research studies examined time-consistency in multi-period mean-variance policies with and without risk-free assets~\cite{zhou2018time}, linear rebalancing approximations under Markovian regime switches~\cite{komatsu2018linear}, and investor-view integration across switching regimes~\cite{oprisor2020multi}. Van Staden et al.~\cite{vanstaden2020surprising} demonstrated that dynamic mean-variance optimization exhibits notable resilience to drift misspecification when paired with realistic allocation bounds, while Wu et al.~\cite{wu2023nonconvex} tackled nonconvex cardinality and transaction constraints in multi-period horizons.

In volatile alternative and retirement settings, Mba et al.~\cite{mba2018differential} applied copula-based differential evolution to multi-period cryptocurrency allocation, and Forsyth et al.~\cite{forsyth2021optimal} derived optimal stochastic control policies for retirement decumulation under variable cash flows. More recently, data-driven sequential decision models have transitioned toward deep reinforcement learning and direct policy optimization, including high-dimensional multi-period allocation by Jiang et al.~\cite{jiang2025high}, decision-informed neural architectures by Hwang et al.~\cite{hwang2026decision}, and direct policy optimization over US multi-asset universes by Broda et al.~\cite{broda2026dynamic}. However, direct end-to-end neural policies frequently lack structural covariance regularization, motivating our integration of multi-period state control inside a hierarchical NCO solver.

\subsection{Goals-Based Wealth Management and Tactical Accumulation}
Modern wealth management increasingly replaces abstract mean-variance utility with tangible investor wealth trajectories and shortfall control~\cite{das2019dynamic, idzorek2025net}. Das et al.~\cite{das2019dynamic} pioneered dynamic portfolio optimization in goals-based wealth management (GBWM), mapping time-to-horizon and current wealth state onto efficient frontiers via stochastic dynamic programming, and later extended the framework to multi-goal trade-offs~\cite{das2021dynamic} and meta-reinforcement learning~\cite{das2026meta}. Complementary mathematical studies established optimal allocation under non-concave goal utilities and wealth constraints~\cite{escobar2022portfolio}, relative Value-at-Risk trajectory bounds~\cite{baeuerle2025relative}, and robust deep reinforcement learning for goal achievement~\cite{bauman2023deep}.

Concurrently, empirical financial economics research highlights the rapid adoption of algorithmic robo-advisory systems for democratizing disciplined multi-period rebalancing and cash-inflow management~\cite{phoon2017robo, reher2024robo, namyslo2025state}. Despite this progress, most GBWM solvers rely on low-dimensional Gaussian asset return assumptions (typically fixed mean-variance portfolios along an efficient frontier), leaving them vulnerable when cross-asset correlations spike simultaneously during crises such as the 2020 liquidity shock and the 2022 monetary tightening cycle.

\subsection{Hierarchical Clustering, HRP, and Nested Clustered Optimization}
To prevent noisy covariance matrix inversion from destabilizing multi-asset allocations~\cite{lopez2018advances, lopez2020machine}, hierarchical portfolio construction extracts tree topologies directly from asset distance metrics~\cite{marti2021review}. Raffinot~\cite{raffinot2017hierarchical, raffinot2018hierarchical} extended Hierarchical Risk Parity (HRP) to equal-risk-contribution and hierarchical minimum-variance allocations, while Molyboga~\cite{molyboga2020modified} introduced volatility-scaled shrinkage refinements for out-of-sample stability. In alternative asset universes, Burggraf and Vyas~\cite{burggraf2020beyond} examined HRP on high-volatility cryptocurrencies, and Cho and Song~\cite{cho2022hierarchical} coupled HRP with peripheral security selection on minimum spanning trees.

Recent developments have refined both the mathematical foundations and computational scalability of clustering-based allocation. James et al.~\cite{james2023semi} proposed semi-metric portfolio optimization to reduce simultaneous asset shocks, Ciciretti and Pallotta~\cite{ciciretti2024network} unified graph centrality with risk parity, Garc{\'i}a-Medina and Rodr{\'i}guez-Camejo~\cite{garciamedina2024rmt} combined Random Matrix Theory filtering with NCO, and Garc{\'i}a-Medina~\cite{garciamedina2025high} analyzed high-dimensional covariance estimators under complex structural regimes. Furthermore, Kouloumpris et al.~\cite{kouloumpris2025portfolio}, Salas Molina et al.~\cite{salasmolina2025empirical, salasmolina2026fast}, and Dekovi{\'c} and Posedel~\cite{dekovic2025hierarchical} systematically benchmarked deep temporal clustering, distance metrics, and fast hierarchical variants. In prior studies, regime-conditioned NCO~\cite{supriadi2026regime} and myopic ST-GAT-NCO~\cite{supriadi2026stgat} confirmed that replacing linear Pearson correlation with learned graph representations improves downside risk separation, yet neither study incorporated multi-period wealth dynamics.

\subsection{Spatio-Temporal Graph Attention Networks in Quantitative Finance}
Foundational graph representation architectures, such as Graph Convolutional Networks~\cite{kipf2017semi}, Graph Attention Networks (GAT)~\cite{velickovic2018graph}, ST-GCN~\cite{yu2018spatio}, ASTGCN~\cite{guo2019attention}, Graph WaveNet~\cite{wu2019graph}, and dynamic self-attention DySAT~\cite{sankar2020dysat}, enabled joint modeling of temporal sequences and adaptive inter-node dependencies. Financial machine learning rapidly adopted these inductive biases~\cite{cao2022ai, corradini2025systematic, sutiene2024enhancing}. Feng et al.~\cite{feng2019temporal} introduced temporal relational ranking for equity prediction, Sawhney et al.~\cite{sawhney2021stock} modeled higher-order stock relations via spatiotemporal hypergraph attention, Xiang et al.~\cite{xiang2022temporal} built temporal heterogeneous GNNs for market forecasting, and Cheng et al.~\cite{cheng2020knowledge} integrated event embeddings with financial knowledge graphs.

For portfolio construction specifically, Ma et al.~\cite{ma2020portfolio}, Zhang et al.~\cite{zhang2020deep}, Almahdi and Yang~\cite{almahdi2017adaptive}, and Jang and Seong~\cite{jang2023deep} established deep return-risk prediction and drawdown-aware policy learning. More directly aligned with relational allocation, Sun et al.~\cite{sun2022deep} fused Conv-Transformers with graph attention, Ekmekcio{\u{g}}lu and P{\i}nar~\cite{ekmekcioglu2023graph} trained GNNs for end-to-end portfolio weighting, Uddin et al.~\cite{uddin2023attention} applied dynamic attention graphs to asset pricing, and Huang et al.~\cite{huang2025deep} evaluated deep reinforcement learning for long-short portfolio optimization. Contemporary 2025--2026 architectures, including STGAT~\cite{feng2025stgat}, FSTGAT for non-stationary markets~\cite{wei2025fstgat}, and graph-attention multi-agent reinforcement learning~\cite{zhang2025graph}, reaffirm the expressive strength of spatio-temporal attention, though typically without multi-period wealth tracking or NCO structural modularity.

\subsection{Financial Data Lakehouses and Temporal Integrity}
Reproducible quantitative modeling across multi-frequency datasets requires rigorous point-in-time data governance to prevent inadvertent lookahead leakage. Modern Lakehouse architectures unify low-cost columnar object storage (Apache Parquet) with transactional schema enforcement and layered Medallion (Bronze, Silver, and Gold) curation~\cite{armbrust2020delta, hai2023data, schneider2024lakehouse}. Empirical benchmarks by Zeng et al.~\cite{zeng2023empirical} demonstrate substantial I/O and compression efficiency gains of columnar Parquet formats for analytical feature queries. Adopting a local Medallion Data Lakehouse in our pipeline guarantees immutable raw provenance, calendar-aligned cross-asset panels, and strictly causal feature retrieval via predicate pushdown.

\section{Data Lakehouse Engineering and Multi-Asset Universe}

\subsection{Medallion Financial Data Lakehouse Architecture}
All empirical experiments are anchored in a self-contained Medallion Data Lakehouse constructed over historical market data strictly scoped from January 1, 2018 through December 31, 2025 (96 full calendar months). Implementing the architecture via Apache Parquet with Snappy compression and Hive-style directory partitioning ensures deterministic schema governance, fast predicate-pushdown reads, and strict point-in-time separation:

{\emergencystretch=1.5em
\begin{itemize}
\item Metadata Catalog Layer (\texttt{\_catalog}): Stores static asset taxonomy (\texttt{asset\_\allowbreak metadata.parquet}) classifying each instrument by asset class, structural role, risk tier, and institutional exposure cap, alongside an automated manifest (\texttt{catalog\_\allowbreak manifest.json}) and data-integrity audit report (\texttt{lakehouse\_\allowbreak audit.json}).
\item Bronze Layer (\texttt{bronze}): Captures immutable raw market ingestions strictly bounded from \texttt{2018-01-01} to \texttt{2025-12-31}, partitioned by \texttt{year=YYYY}. It houses 43,830 daily asset-macro price records, 1,248 raw monthly asset return records, and 96 monthly macroeconomic benchmark observations (\texttt{\string^VIX} and \texttt{\string^IRX}).
\item Silver Layer (\texttt{silver}): Enforces calendar alignment, duplicate-key elimination, and zero-null validation across the 13 investable instruments. Daily panels (37,986 rows) are doubly partitioned by \texttt{asset\_class} and \texttt{year}, while monthly returns are stored in curated wide ($96 \times 13$) and long (1,248 rows) schemas. Macroeconomic regimes (\texttt{macro\_\allowbreak monthly\_\allowbreak regime.parquet}) convert annualized 13-week T-Bill yields (\texttt{\string^IRX}) into monthly risk-free decimal rates $r_{f,t}$ and compute a strictly causal rolling 12-month \texttt{\string^VIX} $z$-score $z_t^{\mathrm{VIX}}$. Across 2018--2025, macroeconomic states span 54 Normal months, 23 Low-Volatility months ($\mathrm{VIX} \le 15$), and 19 Stress months ($\mathrm{VIX} \ge 25$).
\item Gold Layer (\texttt{gold}): Aggregates multi-frequency features into an ML-ready feature store (\texttt{stgat\_\allowbreak node\_\allowbreak features}), merging monthly return and momentum signals with intra-month realized daily volatility, intra-month daily downside semi-deviation, and intra-month maximum drawdown derived from the Silver daily panel. Additionally, 12,168 pre-computed causal rolling 24-month Pearson and downside correlation edges (\texttt{rolling\_\allowbreak graph\_\allowbreak edges}) cover all 72 out-of-sample decision dates from January 2020 through December 2025.
\end{itemize}
}

\begin{table*}[!t]
\centering
\caption{Medallion Financial Data Lakehouse Inventory and Integrity Audit (2018--2025)}
\label{tab:lakehouse_audit}
\resizebox{\textwidth}{!}{%
\begin{tabular}{llrll}
\toprule
Layer & Table / Dataset & Row Count & Partition / Scope & Verified Integrity Status \\
\midrule
Catalog & \texttt{asset\_metadata.parquet} & 15 & 13 Assets + 2 Macro & Complete taxonomy \& weight caps \\
Bronze & \texttt{market\_daily\_raw} & 43,830 & Hive \texttt{year=2018..2025} & Zero nulls, raw daily OHLC/adj. close \\
Bronze & \texttt{market\_monthly\_raw} & 1,248 & Hive \texttt{year=2018..2025} & 96 months $\times$ 13 investable assets \\
Bronze & \texttt{macro\_monthly\_raw} & 96 & 2018-01 to 2025-12 & \texttt{\string^VIX} level \& \texttt{\string^IRX} T-Bill yield \\
Silver & \texttt{asset\_daily\_panel} & 37,986 & \texttt{asset\_class/year} & Zero nulls, 0 duplicate keys \\
Silver & \texttt{asset\_monthly\_returns\_wide} & 96 & $96 \times 13$ curated matrix & Exact 96 months (2018--2025 only) \\
Silver & \texttt{macro\_monthly\_regime} & 96 & Causal VIX $z$-score \& $r_{f,t}$ & 54 Normal, 23 Low-Vol, 19 Stress \\
Gold & \texttt{stgat\_node\_features} & 1,248 & Hive \texttt{year=2018..2025} & Multi-frequency (daily + monthly) \\
Gold & \texttt{rolling\_graph\_edges} & 12,168 & Hive \texttt{year=2020..2025} & 72 OOS dates $\times$ $13 \times 13$ causal edges \\
Gold & \texttt{asset\_summary\_2018\_2025} & 13 & Full 8-year summary & Average risk-free rate: 2.5018\% p.a. \\
\bottomrule
\end{tabular}%
}
\end{table*}

Table~\ref{tab:lakehouse_audit} summarizes the complete inventory and automated verification metrics of the constructed lakehouse. The entire three-layer architecture occupies 1,695.16~KB across 76 Snappy-compressed Parquet files, passing automated audits confirming zero missing values, zero duplicate timestamps, and strict temporal confinement to 2018--2025. Crucially, the \texttt{LakehouseReader} interface enforces a hard point-in-time predicate filter (\texttt{date < decision\_date}) on every Gold query, making future-data leakage structurally impossible during walk-forward training.

\subsection{Multi-Asset Investment Universe (2018--2025)}
Consistent with~\cite{supriadi2026stgat} to enable controlled comparison against single-period graph optimization, our investable universe spans $N = 13$ liquid global ETFs and digital assets bridging three interconnected economic domains across five structural macro pillars: (1) traditional banking-linked money markets, US dollar funding, and sovereign/corporate credit (\texttt{SHV}, \texttt{UUP}, \texttt{IEF}, \texttt{TLT}, \texttt{LQD}, \texttt{HYG} anchored to \texttt{\string^IRX} T-bill benchmarks); (2) global equity and real-asset capital markets (\texttt{SPY}, \texttt{QQQ}, \texttt{EEM}, \texttt{GLD}, \texttt{DBC}, \texttt{VNQ}); and (3) decentralized cryptocurrency networks (\texttt{BTC-USD}).

\begin{figure}[!htbp]
\centering
\includegraphics[width=\columnwidth]{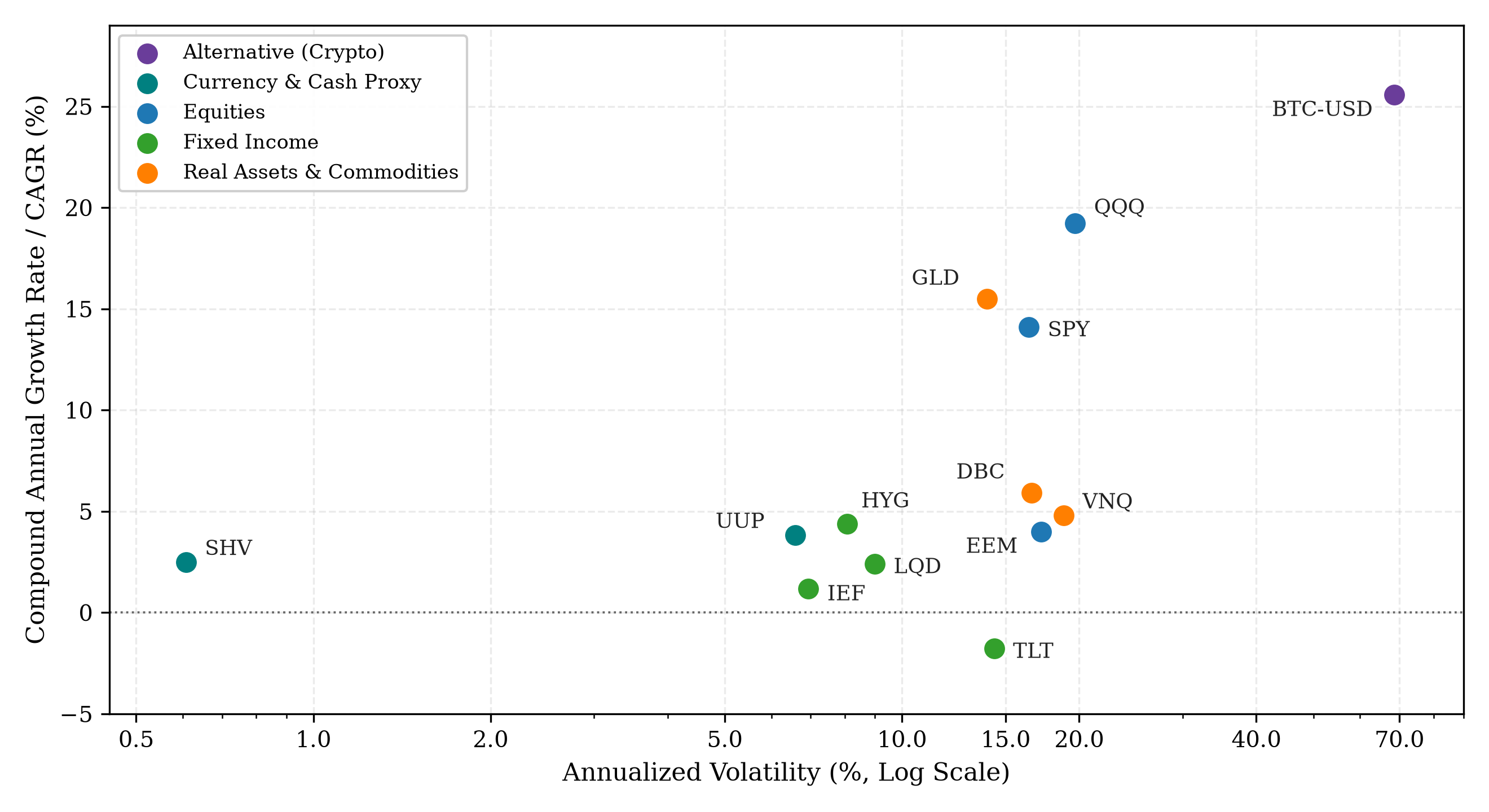}
\caption{Empirical risk-return dispersion of the 13-asset global investment universe from 2018 to 2025 (96 months), plotting annualized volatility on a logarithmic horizontal axis against compound annual growth rate (CAGR) colored by macro asset class.}
\label{fig:asset_universe}
\end{figure}

Table~\ref{tab:asset_universe} and Figure~\ref{fig:asset_universe} present the empirical risk-return dispersion, extreme monthly swings, and institutional weight caps across all 13 instruments over the full 96-month sample (2018--2025). The universe spans nearly two orders of magnitude in annualized volatility, ranging from 0.61\% for short-term treasuries (\texttt{SHV}) up to 68.58\% (with $-37.77\%$ to $+60.25\%$ single-month excursions) for Bitcoin (\texttt{BTC-USD}), motivating strict 10\% cryptocurrency exposure caps relative to the 25\% single-ETF ceiling. Notably, long-duration Treasuries (\texttt{TLT}) suffered a negative compound return ($-1.77\%$ CAGR, $-13.34\%$ cumulative) alongside 14.35\% volatility due to the historic 2022--2023 monetary tightening cycle, breaking the traditional negative stock-bond correlation that classical 60/40 portfolios rely upon. Conversely, gold (\texttt{GLD}) achieved the highest risk-adjusted efficiency in the universe (0.93 excess Sharpe, 15.50\% CAGR, and only 5.73\% downside semi-volatility), demonstrating why adaptive cross-asset clustering is essential for multi-period wealth preservation.

\begin{table*}[!t]
\centering
\caption{Multi-Asset Universe Performance, Extremes, and Exposure Bounds from Gold and Catalog Lakehouse (2018--2025, 96 Months)}
\label{tab:asset_universe}
\resizebox{\textwidth}{!}{%
\begin{tabular}{llrrrrrrrr}
\toprule
Ticker & Asset Class & CAGR (\%) & Ann. Vol (\%) & Downside Vol (\%) & Excess Sharpe & Total Return (\%) & Min Mo. (\%) & Max Mo. (\%) & Max Cap (\%) \\
\midrule
SPY & Equities & 14.11 & 16.43 & 9.44 & 0.74 & 187.48 & $-12.49$ & 12.70 & 25 \\
QQQ & Equities & 19.23 & 19.69 & 10.65 & 0.87 & 308.42 & $-13.60$ & 14.97 & 25 \\
EEM & Equities & 4.00 & 17.23 & 9.97 & 0.17 & 36.83 & $-15.77$ & 15.59 & 25 \\
IEF & Fixed Income & 1.19 & 6.94 & 4.15 & $-0.16$ & 9.88 & $-4.74$ & 4.55 & 25 \\
TLT & Fixed Income & $-1.77$ & 14.35 & 8.00 & $-0.23$ & $-13.34$ & $-9.42$ & 11.05 & 25 \\
HYG & Fixed Income & 4.38 & 8.07 & 5.28 & 0.26 & 40.91 & $-10.03$ & 6.70 & 25 \\
LQD & Fixed Income & 2.41 & 8.99 & 5.39 & 0.03 & 21.00 & $-6.70$ & 7.57 & 25 \\
GLD & Real Assets & 15.50 & 13.94 & 5.73 & 0.93 & 216.67 & $-7.15$ & 11.76 & 25 \\
DBC & Real Assets & 5.92 & 16.60 & 10.28 & 0.28 & 58.46 & $-17.34$ & 10.20 & 25 \\
VNQ & Real Assets & 4.80 & 18.83 & 11.59 & 0.21 & 45.51 & $-19.39$ & 12.08 & 25 \\
UUP & Currency \& Cash & 3.83 & 6.59 & 3.76 & 0.22 & 35.08 & $-4.73$ & 4.83 & 25 \\
SHV & Currency \& Cash & 2.50 & 0.61 & 0.33 & $-0.05$ & 21.81 & $-0.08$ & 0.51 & 25 \\
BTC-USD & Alternative (Crypto) & 25.57 & 68.58 & 31.39 & 0.62 & 518.16 & $-37.77$ & 60.25 & 10 \\
\bottomrule
\end{tabular}%
}
\end{table*}

\begin{figure}[!htbp]
\centering
\includegraphics[width=\columnwidth]{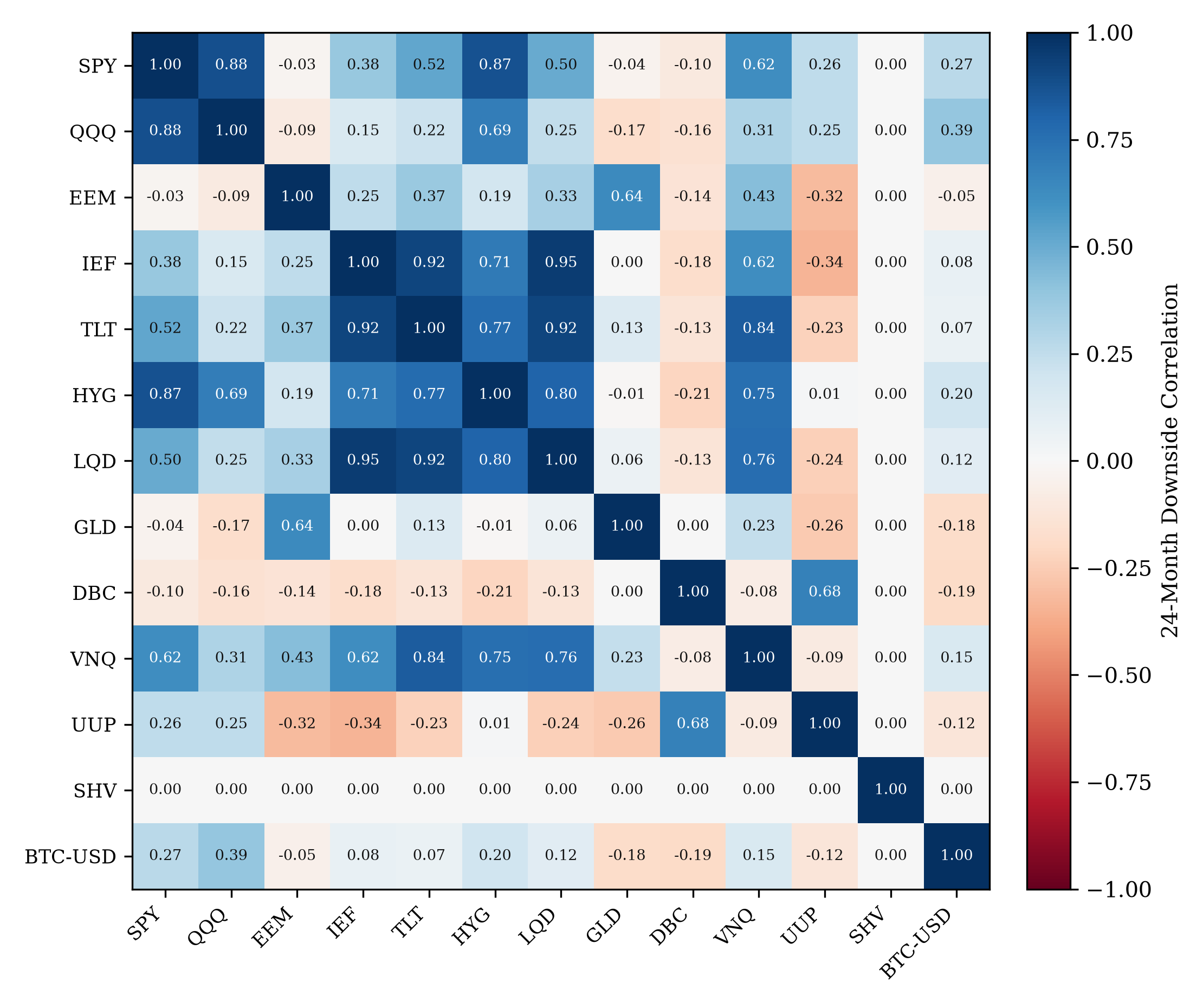}
\caption{Strictly causal 24-month downside correlation matrix across all 13 investable instruments queried from the Gold Data Lakehouse (\texttt{rolling\_graph\_edges}) at the terminal rebalance boundary (December 31, 2025).}
\label{fig:causal_corr_matrix}
\end{figure}

To complement the marginal dispersion in Figure~\ref{fig:asset_universe}, Figure~\ref{fig:causal_corr_matrix} visualizes the Gold Lakehouse causal 24-month downside correlation graph (\texttt{rolling\_graph\_edges}) at the terminal evaluation boundary (December 31, 2025). Two persistent cross-ecosystem structural features emerge cleanly from the strictly past-only matrix: (1) high downside co-movement within risk assets (between \texttt{SPY} and \texttt{QQQ} at $0.88$, and between \texttt{SPY} and \texttt{HYG} at $0.87$) and across fixed-income duration (\texttt{IEF}, \texttt{TLT}, and \texttt{LQD} spanning $0.92\text{--}0.95$), alongside positive stock and bond tail coupling (\texttt{SPY} and \texttt{TLT} at $0.52$) carried over from the inflationary bond selloff; and (2) genuine defensive orthogonality from real-asset and currency hedges, where \texttt{GLD} maintains near-zero or negative downside correlation against US equities ($-0.04$ with \texttt{SPY}, $-0.17$ with \texttt{QQQ}) and \texttt{UUP} offsets bond and gold drawdowns ($-0.34$ with \texttt{IEF}, $-0.26$ with \texttt{GLD}). These block structures directly inform Stage-1 intra-cluster risk budgeting inside the ST-GAT-NCO optimizer.

\section{Methodology: Multi-Period ST-GAT-NCO Framework}

\subsection{Non-Self-Financing Wealth Dynamics and Friction Accounting}
Consider a discrete-time accumulation horizon of $T$ monthly periods indexed by $t \in \{0, 1, \dots, T-1\}$ across $N = 13$ investable assets. An investor begins with initial wealth $W_0 > 0$, contributes deterministic or growing periodic cash inflows $C_t \ge 0$ at the start of month $t$, and seeks to accumulate terminal wealth $W_T$ relative to a compounding benchmark trajectory $W_t^*$ defined at annualized target growth rate $r^*$:
\begin{equation}
\begin{aligned}
W_{t+1}^* &= \big(W_t^* + C_t\big)\big(1 + r_m^*\big), \\
r_m^* &= (1 + r^*)^{1/12} - 1, \qquad W_0^* = W_0.
\end{aligned}
\end{equation}
Total contributed capital after $t$ steps is $K_t = W_0 + \sum_{s=0}^{t-1} C_s$. Prior to executing the monthly rebalance at step $t$, total pre-rebalance capital equals $W_t^{\mathrm{pre}} = W_t + C_t$, while pre-inflow holdings reside in drifted dollar positions $\mathbf{v}_t^{\mathrm{old}} = W_t \mathbf{w}_t^{\mathrm{drifted}}$. Selecting a target allocation vector $\mathbf{w}_t \in \Delta^N$ yields new dollar holdings $\mathbf{v}_t^{\mathrm{new}} = W_t^{\mathrm{pre}} \mathbf{w}_t$. Under a symmetric institutional fee rate $\kappa = 10~\text{bps} = 0.0010$ charged per dollar bought or sold, execution cost and realized wealth transition are governed by:
\begin{equation}
\begin{aligned}
\mathrm{Fee}_t &= \kappa \sum_{i=1}^{N} \big|W_t^{\mathrm{pre}} w_{t,i} - W_t w_{t,i}^{\mathrm{drifted}}\big|, \\
W_{t+1} &= \big(W_t^{\mathrm{pre}} - \mathrm{Fee}_t\big)\big(1 + \mathbf{w}_t^\top \mathbf{r}_{t+1}\big),
\end{aligned}
\end{equation}
where $\mathbf{r}_{t+1} \in \mathbb{R}^N$ denotes realized asset returns during month $t+1$. Notice that deploying fresh inflow $C_t$ without liquidating existing holdings satisfies $\sum_i |v_{t,i}^{\mathrm{new}} - v_{t,i}^{\mathrm{old}}| = C_t$, whereas active rebalancing turnover beyond cash deployment equals $\mathrm{TO}_t = \frac{1}{2 W_t^{\mathrm{pre}}}\max\big(0, \sum_i |v_{t,i}^{\mathrm{new}} - v_{t,i}^{\mathrm{old}}| - C_t\big)$. Post-return drifted weights entering step $t+1$ update via $w_{t+1,i}^{\mathrm{drifted}} = w_{t,i}(1 + r_{t+1,i}) / (1 + \mathbf{w}_t^\top \mathbf{r}_{t+1})$.

\subsection{Causal Spatio-Temporal Graph Attention Representation}
At each decision boundary $t$, the \texttt{LakehouseReader} retrieves a strictly non-anticipative feature tensor $\mathbf{X}_t \in \mathbb{R}^{N \times F \times L}$ containing the trailing $L = 12$ months strictly preceding month $t$ across $F = 7$ multi-frequency Gold channels: 1-month return, 3-month rolling volatility, 3-month downside semi-deviation, 3-month cumulative momentum, cross-sectional relative strength, intra-month daily realized annualized volatility, and causal VIX $z$-score. Each feature channel is cross-sectionally and temporally standardized and clipped to $[-4, 4]$. A dynamic adjacency graph $\mathbf{A}_t \in \{0, 1\}^{N \times N}$ is constructed from the Gold causal 24-month correlation matrix $\mathbf{C}_t$ via thresholding $|C_{t,ij}| \ge 0.30$ while preserving self-loops and nearest-neighbor connectivity~\cite{supriadi2026stgat}.

Following~\cite{supriadi2026stgat}, the ST-GAT encoder processes $\mathbf{X}_t$ through two residual dilated causal 1D-convolutional blocks (dilation factors 1 and 2, kernel size 2) followed by two multi-head Graph Attention layers ($H = 4$ heads)~\cite{velickovic2018graph}. Projecting final node embeddings onto the unit hypersphere $\mathbf{z}_{t,i} \in \mathbb{S}^{d-1}$ ($d = 16$) yields a pairwise angular metric distance matrix for hierarchical clustering:
\begin{equation}
D_{t,ij} = \sqrt{\max\big(0,\, 2(1 - \mathbf{z}_{t,i}^\top \mathbf{z}_{t,j})\big)}.
\end{equation}
In addition to latent structural embeddings, two multi-task prediction heads produce standardized asset return forecasts $\hat{\boldsymbol{\mu}}_t^{\mathrm{GAT}}$ and forward downside volatility forecasts $\hat{\boldsymbol{\sigma}}_t^{\mathrm{GAT}}$. At each walk-forward month $t$, the encoder is incrementally trained for 20 Adam epochs against strictly historical targets ($\bar{\mathbf{r}}_{<t}$ and historical downside semi-deviation) regularized by graph smoothness $\sum_{i,j} A_{t,ij}\|\mathbf{z}_{t,i} - \mathbf{z}_{t,j}\|_2^2$.

\subsection{State-Dependent Multi-Period NCO and Bellman Surrogate Control}
Rather than applying myopic risk minimization~\cite{supriadi2026stgat}, Multi-Period ST-GAT-NCO formulates allocation as a state-dependent control policy over $s_t = (\tau_t, \rho_t, z_t^{\mathrm{VIX}}, \mathrm{VIX}_t, \mathbf{w}_t^{\mathrm{post}})$. Conceptually, multi-period wealth optimization under stochastic returns maximizes expected terminal value $V_0(W_0) = \sup_{\{\mathbf{w}_t\}} \mathbb{E}[U(W_T, W_T^*)]$ governed by Bellman's optimality principle:
\begin{multline}
V_t(W_t, \mathbf{w}_t^{\mathrm{drifted}}) = \max_{\mathbf{w}_t \in \Delta^N} \mathbb{E}_t\Big[ V_{t+1}\Big(\big(W_t^{\mathrm{pre}} - \mathrm{Fee}_t(\mathbf{w}_t)\big) \\
\times\big(1 + \mathbf{w}_t^\top \mathbf{r}_{t+1}\big),\, \mathbf{w}_{t+1}^{\mathrm{drifted}}\Big) \Big].
\end{multline}
Because exact dynamic programming over $N = 13$ continuous state dimensions suffers from the curse of dimensionality~\cite{boyd2017multi, das2019dynamic}, we operationalize a tractable second-order Bellman surrogate~\cite{boyd2017multi} in which future continuation curvature ($-\partial V_{t+1}/\partial W$ and marginal shortfall sensitivity) is parameterized directly by three observable investor-market constructs: (i) remaining horizon fraction $\tau_t = (T - t)/T \in (0, 1]$, measuring time remaining for compounding recovery; (ii) wealth funding ratio $\rho_t = W_t^{\mathrm{pre}} / (W_t^* + C_t)$, quantifying surplus or deficit relative to the target trajectory; and (iii) post-inflow zero-liquidation anchor $\mathbf{w}_t^{\mathrm{post}} = \mathbf{w}_t^{\mathrm{drifted}}(W_t / W_t^{\mathrm{pre}})$, identifying the exact portfolio weights achievable by deploying $C_t$ without selling existing holdings.

First, forward ST-GAT downside predictions $\hat{\boldsymbol{\sigma}}_t^{\mathrm{GAT}}$ smoothly modulate the historical causal downside semi-covariance $\mathbf{S}_t^-$ (computed relative to causal $r_{f,t-1}$):
\begin{equation}
\begin{aligned}
\tilde{\mathbf{S}}_t^- &= \mathrm{diag}(\mathbf{s}_t)\,\mathbf{S}_t^-\,\mathrm{diag}(\mathbf{s}_t) + 10^{-6}\mathbf{I}, \\
s_{t,i} &= \sqrt{0.70 + 0.30\,\mathrm{clip}\!\left(\frac{\hat{\sigma}_{t,i}^{\mathrm{GAT}}}{\sqrt{S_{t,ii}^-}},\, 0.75,\, 1.35\right)}.
\end{aligned}
\end{equation}
Expected monthly returns combine dual-horizon causal averages (50\% 24-month structural mean and 50\% 12-month regime mean, reducing inflection lag at macro turning points) with the ST-GAT signal: $\hat{\boldsymbol{\mu}}_t = 0.65\,\hat{\boldsymbol{\mu}}_t^{\mathrm{causal}} + 0.35\,\hat{\boldsymbol{\mu}}_t^{\mathrm{GAT}}$.

Second, three state controls modulate growth tilt $\gamma_t$ and downside risk aversion $\lambda_{\mathrm{risk},t}$:
\begin{itemize}
\item Terminal Horizon Glidepath: $g_t = \mathrm{clip}(0.55 + 0.45\min(1, \tau_t / 0.30),\allowbreak 0.55,\allowbreak 1.0)$ smoothly de-risks portfolios during the final 30\% of the accumulation horizon, paired with a rising defensive short-Treasury floor $w_{\min,\mathrm{SHV}}(t) = 0.10 \max(0, 1 - \tau_t / 0.25)$.
\item Macroeconomic Stress Gate: Triggers crisis defense ($m_t = 0.25$, elevating cash floor to 15\%) when $z_t^{\mathrm{VIX}} \ge 1.5$ or $\mathrm{VIX}_t \ge 28.0$, and elevated caution ($m_t = 0.65$) when $z_t^{\mathrm{VIX}} \ge 0.75$.
\item Funding-Ratio Adaptation: Applies surplus lock-in ($f_t = 0.80$, with a 10\% late-stage cash floor when $\rho_t \ge 1.12$ and $\tau_t \le 0.30$) once $\rho_t \ge 1.08$, and calm-regime catch-up ($f_t = 1.15$) when $\rho_t < 0.96$ and $z_t^{\mathrm{VIX}} < 0.75$.
\end{itemize}
Combining these pre-specified, domain-calibrated state controls yields $\gamma_t = 0.75\, g_t\, m_t\, f_t$ and $\lambda_{\mathrm{risk},t} = 1.0 + 0.75(1 - g_t) + 0.85\,\mathbb{I}_{\mathrm{crisis}} + 0.35\,\mathbb{I}_{\mathrm{caution}}(1 - \mathbb{I}_{\mathrm{crisis}})$. Required accumulation return adjusts dynamically to close any shortfall gap: $r_{\mathrm{req},t} = r_m^* + 0.25 \max(0, 1 - \rho_t) / \max(12\tau_t, 3)$.

Third, Ward hierarchical clustering over the ST-GAT angular distance matrix $\mathbf{D}_t$ selects $K_t \in \{2, 3, 4\}$ asset clusters maximizing silhouette score. In Stage~1 (intra-cluster), rather than pure minimum variance (which starves equity exposure whenever equities co-cluster with low-volatility bonds), each cluster solves a downside risk-adjusted utility sub-problem:
\begin{equation}
\begin{aligned}
\mathbf{w}_{c,t}^{\mathrm{intra}} = \arg\min_{\mathbf{w}_c \in \Delta^{|c|}} \;&\frac{\lambda_{\mathrm{risk},t}}{2}\,\mathbf{w}_c^\top \tilde{\mathbf{S}}_{c,t}^- \mathbf{w}_c \\
&- 0.55\,\gamma_t\,\mathbf{w}_c^\top \hat{\boldsymbol{\mu}}_{c,t}.
\end{aligned}
\end{equation}
In Stage~2 (inter-cluster), cluster weights $\mathbf{w}_{\mathrm{inter}} \in [\underline{c}, 0.70]^{K_t}$ with $\underline{c} = \min(0.05, 0.50/K_t)$ (satisfying $\sum_k w_{\mathrm{inter},k} = 1$ and full asset projection $\mathbf{w} = \mathbf{W}_t^{\mathrm{intra}}\mathbf{w}_{\mathrm{inter}}$) minimize the multi-period accumulation objective:
\begin{equation}
\begin{aligned}
J_t(\mathbf{w}) = \;&\frac{\lambda_{\mathrm{risk},t}}{2}\,\mathbf{w}^\top \tilde{\mathbf{S}}_t^- \mathbf{w} - \gamma_t\,\mathbf{w}^\top \hat{\boldsymbol{\mu}}_t \\
&+ \lambda_{\mathrm{sf},t}\max\!\big(0, r_{\mathrm{req},t} - \mathbf{w}^\top \hat{\boldsymbol{\mu}}_t\big)^2 \\
&+ \lambda_{\mathrm{turn}}\|\mathbf{w} - \mathbf{w}_t^{\mathrm{post}}\|_2^2 \\
&+ \lambda_{\mathrm{sell}}\|\max(0, \mathbf{w}_t^{\mathrm{post}} - \mathbf{w})\|_2^2,
\end{aligned}
\end{equation}
where $\lambda_{\mathrm{sf},t} = 10.0\,g_t\,m_t$, $\lambda_{\mathrm{turn}} = 0.005$, and $\lambda_{\mathrm{sell}} = 0.012$. Because shrinking below $\mathbf{w}_t^{\mathrm{post}}$ requires selling existing holdings, the asymmetric quadratic penalty $\lambda_{\mathrm{sell}}$ routes fresh monthly inflows $C_t$ preferentially into underweight target clusters before liquidating appreciated positions. Finally, $\mathbf{w}$ is projected onto institutional exposure bounds ($w_i \in [0, 0.25]$, $w_{\mathrm{BTC}} \in [0, 0.10]$, and $w_{\mathrm{SHV}} \ge w_{\min,\mathrm{SHV}}(t)$) by minimizing $\|\mathbf{w} - \mathbf{w}_{\mathrm{NCO}}\|_2^2 + 0.08\,\|\max(0, \mathbf{w}_t^{\mathrm{post}} - \mathbf{w})\|_2^2$ to preserve inflow-routing proximity.

\section{Experimental Results and Discussion}

\subsection{Experimental Protocol and Benchmarks}
Using the initial 24 months (January 2018 to December 2019) exclusively as the initial warm-up history, we conduct strictly non-anticipative walk-forward testing across the 72-month out-of-sample window from January 2020 to December 2025 (6.0 years). All benchmarks operate under identical multi-period cash inflows and 10~bps transaction costs:
\begin{enumerate}
\item Equal-Weight ($1/N$): Naive equal allocation across all 13 assets rebalanced monthly with cash inflows.
\item 60/40 Balanced (\texttt{SPY}/\texttt{IEF}): Classic institutional multi-asset accumulation benchmark.
\item Markowitz Minimum Variance (MVO Min-Var): Rolling 24-month covariance minimization subject to identical asset caps.
\item Hierarchical Risk Parity (HRP): Single-linkage tree bisection and inverse-variance allocation under identical asset caps.
\item Myopic ST-GAT-NCO~\cite{supriadi2026stgat}: Single-period downside NCO over ST-GAT angular clusters without multi-period state controls, glidepath cash floor, or shortfall penalty.
\item Multi-Period ST-GAT-NCO (Proposed): Full state-dependent wealth accumulation architecture.
\end{enumerate}

\subsection{Main 72-Month Accumulation Performance}
Table~\ref{tab:main_72m} reports the comprehensive audited performance across our primary accumulation track (\$10,000 initial capital plus \$500 monthly inflows, totaling $K_T = \$46,000$ contributed capital against an 8.0\% p.a. compounding target of $W_T^* = \$61,769.23$). Across all six competing strategies, Multi-Period ST-GAT-NCO delivers the highest terminal wealth (\$73,001.68, representing \$27,001.68 net profit and a 1.587$\times$ accumulation multiple), the highest money-weighted internal rate of return (12.55\% p.a.), the highest time-weighted CAGR (12.06\%), and the highest excess Sharpe ratio (0.83).

\begin{table*}[!t]
\centering
\caption{Main 72-Month Multi-Period Tactical Wealth Accumulation Performance (2020--2025, \$10k Initial + \$500/mo, Net of 10~bps Fees)}
\label{tab:main_72m}
\resizebox{\textwidth}{!}{%
\begin{tabular}{lrrrrrrrrr}
\toprule
Strategy & Term. Wealth (\$) & Net Gain (\$) & Multiple & IRR (\% p.a.) & TWR CAGR (\%) & Ann. Vol (\%) & Sharpe & Sortino & Max DD (\%) \\
\midrule
Equal-Weight (1/N) & 68,999.17 & 22,999.17 & 1.500$\times$ & 11.01 & 11.14 & 11.11 & 0.77 & 1.43 & $-19.48$ \\
60/40 Balanced (SPY/IEF) & 65,737.81 & 19,737.81 & 1.429$\times$ & 9.69 & 9.09 & 11.55 & 0.58 & 1.02 & $-20.52$ \\
MVO Min-Variance & 53,577.10 & 7,577.10 & 1.165$\times$ & 4.14 & 3.46 & 2.62 & 0.30 & 0.49 & $-3.26$ \\
HRP & 52,000.27 & 6,000.27 & 1.130$\times$ & 3.33 & 2.62 & 0.73 & $-0.09$ & $-0.37$ & $-0.57$ \\
Myopic ST-GAT-NCO & 65,974.35 & 19,974.35 & 1.434$\times$ & 9.79 & 10.89 & 12.32 & 0.69 & 1.54 & $-22.40$ \\
Multi-Period ST-GAT-NCO (Proposed) & 73,001.68 & 27,001.68 & 1.587$\times$ & 12.55 & 12.06 & 11.36 & 0.83 & 1.51 & $-18.70$ \\
\midrule
Strategy (Continued) & Ulcer Index (\%) & Calmar & Term. Funding & Path Attain. (\%) & Mean Shortfall (\%) & Max Shortfall (\%) & Turnover (\%/mo) & Total Fees (\$) & \\
\midrule
Equal-Weight (1/N) & 6.76 & 0.57 & 1.117$\times$ & 69.4 & 1.46 & 10.29 & 1.11 & 101.36 & \\
60/40 Balanced (SPY/IEF) & 6.99 & 0.44 & 1.064$\times$ & 51.4 & 3.07 & 15.95 & 0.22 & 56.33 & \\
MVO Min-Variance & 0.89 & 1.06 & 0.867$\times$ & 1.4 & 10.26 & 15.43 & 2.42 & 151.25 & \\
HRP & 0.24 & 4.63 & 0.842$\times$ & 0.0 & 11.46 & 15.82 & 0.72 & 70.93 & \\
Myopic ST-GAT-NCO & 11.34 & 0.49 & 1.068$\times$ & 61.1 & 1.76 & 7.23 & 12.62 & 694.00 & \\
Multi-Period ST-GAT-NCO (Proposed) & 7.27 & 0.64 & 1.182$\times$ & 65.3 & 1.75 & 9.34 & 15.74 & 803.23 & \\
\bottomrule
\end{tabular}%
}
\end{table*}

Crucially, Table~\ref{tab:main_72m} exposes three empirical insights. First, purely defensive allocators such as MVO Minimum Variance (3.46\% CAGR) and HRP (2.62\% CAGR) exhibit minimal drawdowns ($-3.26\%$ and $-0.57\%$) because inverse-variance sizing concentrates capital into 0.61\%-volatility \texttt{SHV} and bonds; however, this conservatism creates substantial wealth shortfall, finishing at 0.867$\times$ and 0.842$\times$ of the target trajectory with only 1.4\% (1/72 months) and 0.0\% (0/72 months) path attainment, respectively. Second, the ablation comparison against Myopic ST-GAT-NCO~\cite{supriadi2026stgat} isolates the cumulative benefit of multi-period state conditioning and risk-adjusted intra-cluster sizing: Multi-Period ST-GAT-NCO generates +\$7,027.33 higher net terminal wealth (\$73,001.68 vs. \$65,974.35), +276~bps higher IRR (12.55\% vs. 9.79\%), +0.14 higher Sharpe (0.83 vs. 0.69), shallower maximum drawdown ($-18.70\%$ vs. $-22.40\%$), higher path attainment (65.3\%, 47/72 months vs. 61.1\%, 44/72 months), and a 35.9\% reduction in Ulcer Index pain (7.27\% vs. 11.34\%). Third, active regime rotation raises monthly turnover to 15.74\%/mo (\$803.23 fees) compared to Myopic ST-GAT-NCO (12.62\%/mo, \$694.00 fees) and Equal-Weight (1.11\%/mo, \$101.36 fees); nevertheless, incremental execution costs (\$109.23 above Myopic ST-GAT-NCO) are far outweighed by the +\$7,027.33 net gain in terminal wealth, while Subsection~V-E verifies that the post-inflow anchor lowers churn relative to an unregularized multi-period baseline.

\begin{figure}[!htbp]
\centering
\includegraphics[width=\columnwidth]{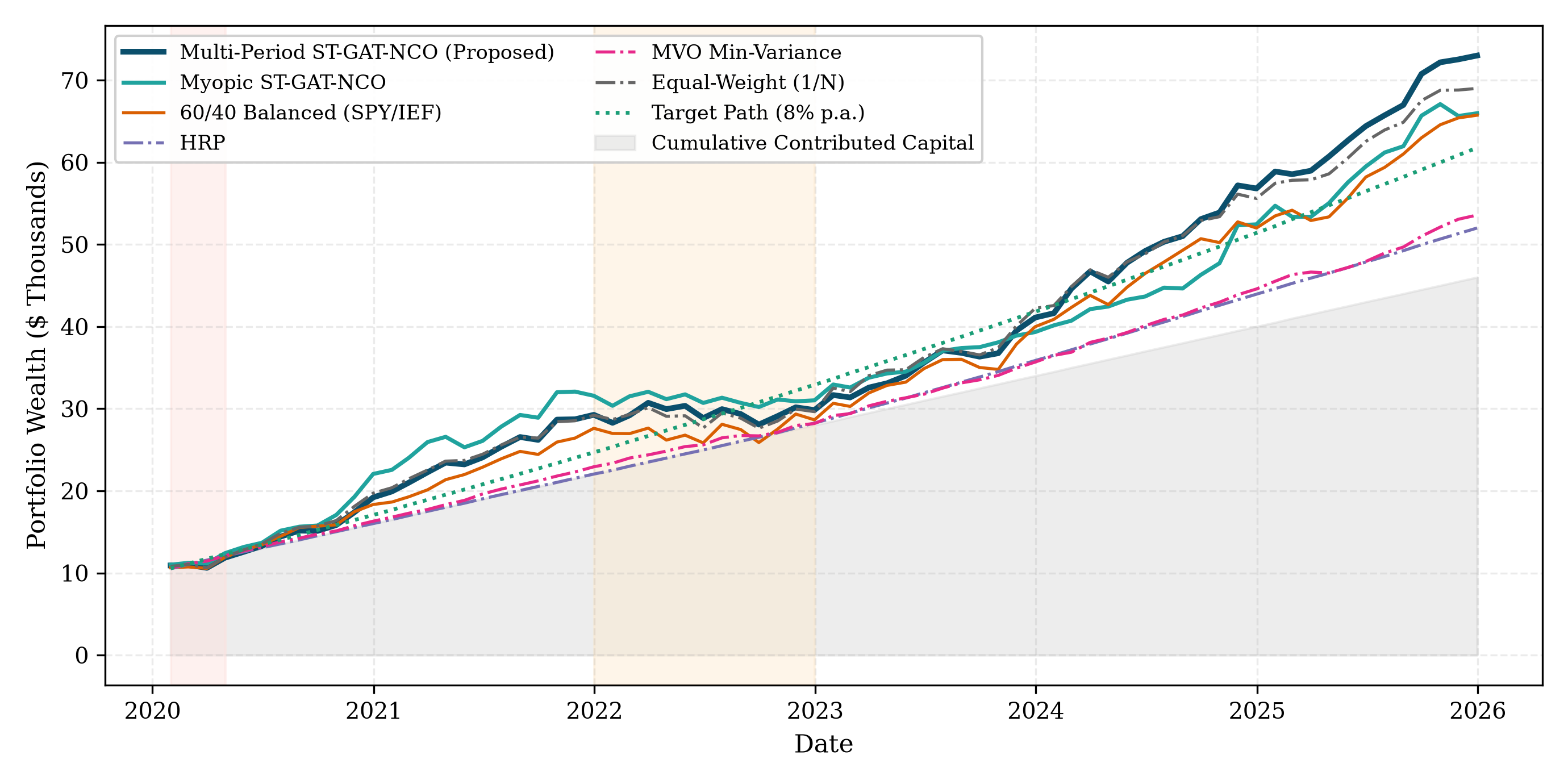}
\caption{Out-of-sample cumulative portfolio wealth trajectories (2020--2025) under \$10,000 initial wealth and \$500/month contributions net of 10~bps transaction costs, benchmarked against the 8.0\% p.a. compounding target path and cumulative contributed capital.}
\label{fig:wealth_trajectories}
\end{figure}

Figure~\ref{fig:wealth_trajectories} visualizes these compounding trajectories from 2020 through 2025. While Myopic ST-GAT-NCO accelerates aggressively during the 2020--2021 liquidity expansion, it stalls persistently underneath the target trajectory throughout 2023--2024 due to backward-looking covariance drag. Conversely, Multi-Period ST-GAT-NCO maintains disciplined proximity during the 2022 tightening shock and decisively separates upward throughout the 2023--2025 disinflation expansion, ending 18.2\% ahead of the 8.0\% benchmark path.

\begin{figure}[!htbp]
\centering
\includegraphics[width=\columnwidth]{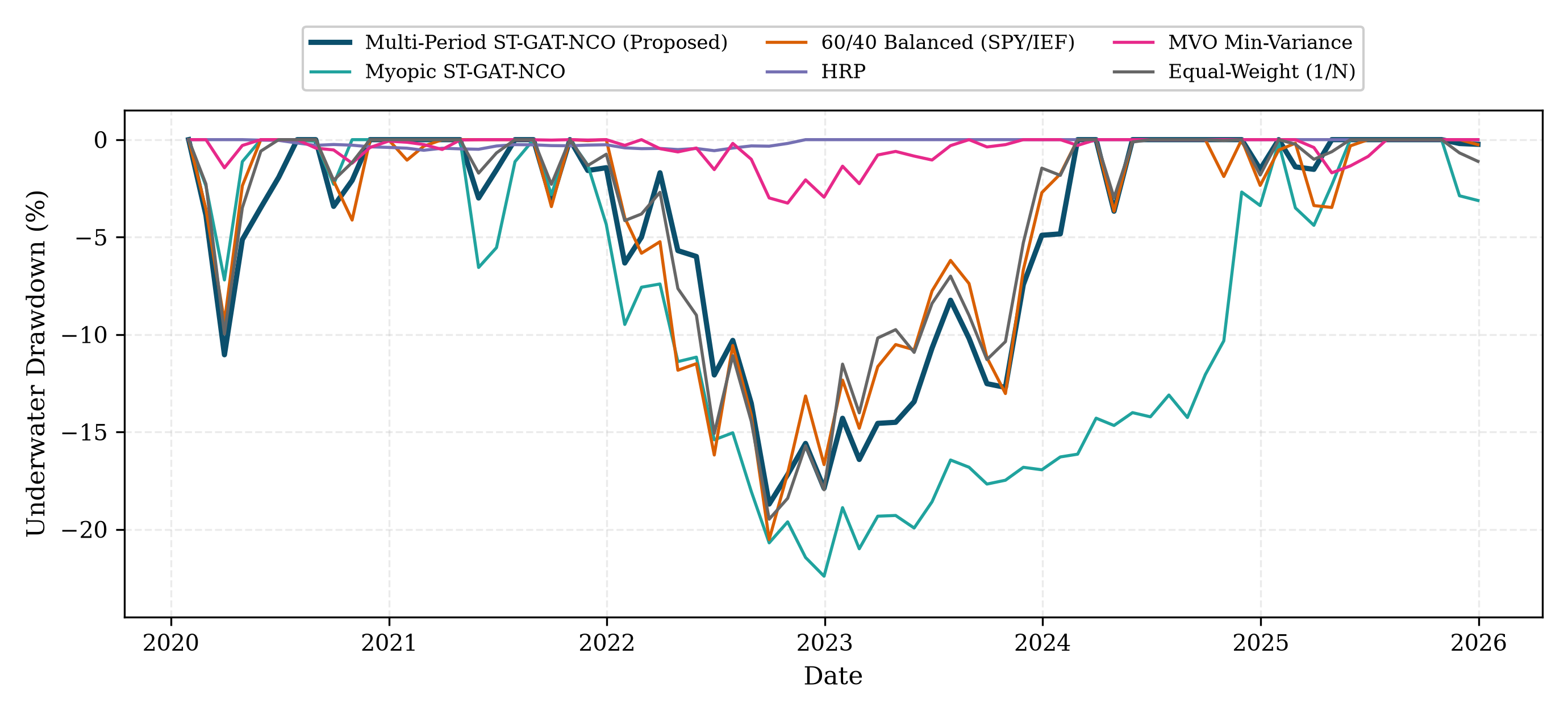}
\caption{Time-weighted underwater drawdown trajectories across all six strategies over the 72-month walk-forward evaluation window (January 2020 to December 2025).}
\label{fig:underwater_drawdowns}
\end{figure}

\begin{figure}[!htbp]
\centering
\includegraphics[width=\columnwidth]{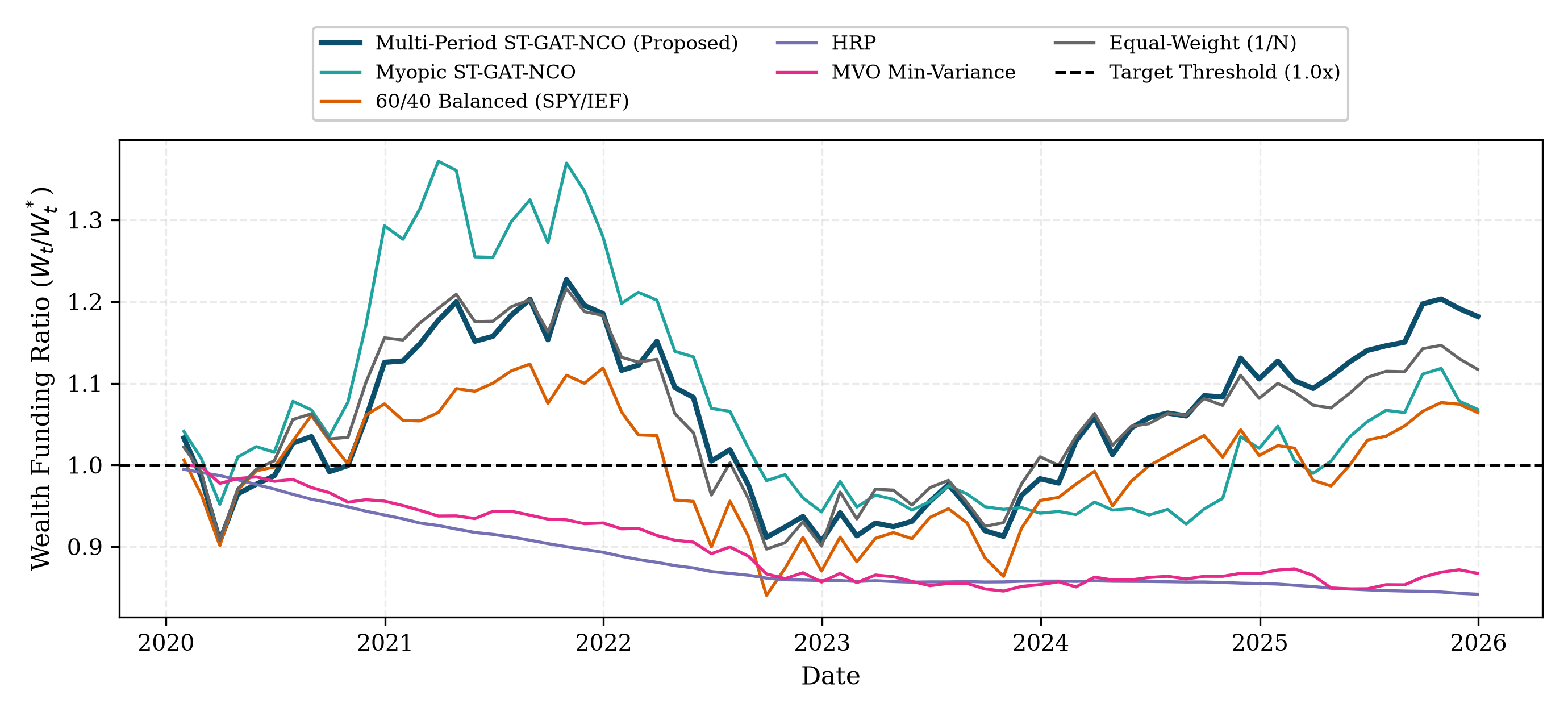}
\caption{Dynamic wealth funding ratio $W_t / W_t^*$ relative to the 1.0$\times$ target threshold across the 72-month accumulation horizon.}
\label{fig:funding_ratio}
\end{figure}

Figures~\ref{fig:underwater_drawdowns} and~\ref{fig:funding_ratio} further clarify the sequence-of-returns dynamics underlying Table~\ref{tab:main_72m}. In Figure~\ref{fig:underwater_drawdowns}, Myopic ST-GAT-NCO remains underwater for over two consecutive years between early 2022 and late 2024 (reaching $-22.40\%$), inflating its Ulcer Index to 11.34\%. By contrast, Multi-Period ST-GAT-NCO limits maximum drawdown to $-18.70\%$ and recovers cleanly to new equity highs by early 2024, experiencing minimal ($-4.88\%$) retracements during the final two years. Figure~\ref{fig:funding_ratio} confirms that the proposed model's funding ratio climbs monotonically from its October 2022 trough (0.91$\times$) back above 1.0$\times$ in early 2024 and reaches 1.182$\times$ at horizon termination, outperforming every competing trajectory at $T = 72$.

\subsection{Cash-Flow Sensitivity and Rolling 36-Month Empirical Attainment}
Because real-world accumulators differ substantially in contribution cadence, Table~\ref{tab:cashflow_sensitivity} evaluates two structural perturbations over the identical 72-month window: a pure self-financing Lump-Sum endowment (\$50,000 initial capital, $C_t = \$0$, 8.0\% target) and a Step-Up Accumulator (\$5,000 initial capital plus \$500 monthly inflows escalating 5\% annually against a more demanding 9.0\% p.a. compounding target).

\begin{table*}[!t]
\centering
\caption{Cash-Flow Schedule Sensitivity Analysis: Lump-Sum vs. Step-Up 5\% DCA (2020--2025, Net of 10~bps Fees)}
\label{tab:cashflow_sensitivity}
\resizebox{\textwidth}{!}{%
\begin{tabular}{llrrrrrrr}
\toprule
Scenario & Strategy & Term. Wealth (\$) & IRR (\% p.a.) & TWR CAGR (\%) & Sharpe & Max DD (\%) & Path Attain. (\%) & Fees (\$) \\
\midrule
Lump-Sum (\$50k) & Equal-Weight (1/N) & 94,275.04 & 11.15 & 11.15 & 0.77 & $-19.48$ & 83.3 & 218.87 \\
Lump-Sum (\$50k) & 60/40 Balanced (SPY/IEF) & 84,306.11 & 9.10 & 9.10 & 0.58 & $-20.52$ & 50.0 & 125.55 \\
Lump-Sum (\$50k) & MVO Min-Variance & 61,372.96 & 3.47 & 3.47 & 0.30 & $-3.25$ & 1.4 & 281.93 \\
Lump-Sum (\$50k) & HRP & 58,434.29 & 2.63 & 2.63 & $-0.07$ & $-0.53$ & 0.0 & 133.73 \\
Lump-Sum (\$50k) & Myopic ST-GAT-NCO & 92,935.48 & 10.88 & 10.88 & 0.69 & $-22.40$ & 98.6 & 1,455.56 \\
Lump-Sum (\$50k) & Multi-Period ST-GAT-NCO (Proposed) & 98,784.43 & 12.02 & 12.02 & 0.82 & $-18.70$ & 70.8 & 1,645.68 \\
\midrule
Step-Up 5\% DCA & Equal-Weight (1/N) & 65,570.06 & 11.04 & 11.14 & 0.77 & $-19.48$ & 65.3 & 86.36 \\
Step-Up 5\% DCA & 60/40 Balanced (SPY/IEF) & 63,290.31 & 9.95 & 9.08 & 0.58 & $-20.53$ & 43.1 & 50.97 \\
Step-Up 5\% DCA & MVO Min-Variance & 52,772.24 & 4.36 & 3.46 & 0.30 & $-3.26$ & 0.0 & 132.94 \\
Step-Up 5\% DCA & HRP & 51,371.34 & 3.53 & 2.61 & $-0.10$ & $-0.59$ & 0.0 & 64.77 \\
Step-Up 5\% DCA & Myopic ST-GAT-NCO & 62,511.66 & 9.57 & 10.89 & 0.69 & $-22.40$ & 52.8 & 576.97 \\
Step-Up 5\% DCA & Multi-Period ST-GAT-NCO (Proposed) & 69,678.85 & 12.91 & 12.18 & 0.84 & $-18.77$ & 61.1 & 683.85 \\
\bottomrule
\end{tabular}%
}
\end{table*}

\begin{figure}[!htbp]
\centering
\includegraphics[width=\columnwidth]{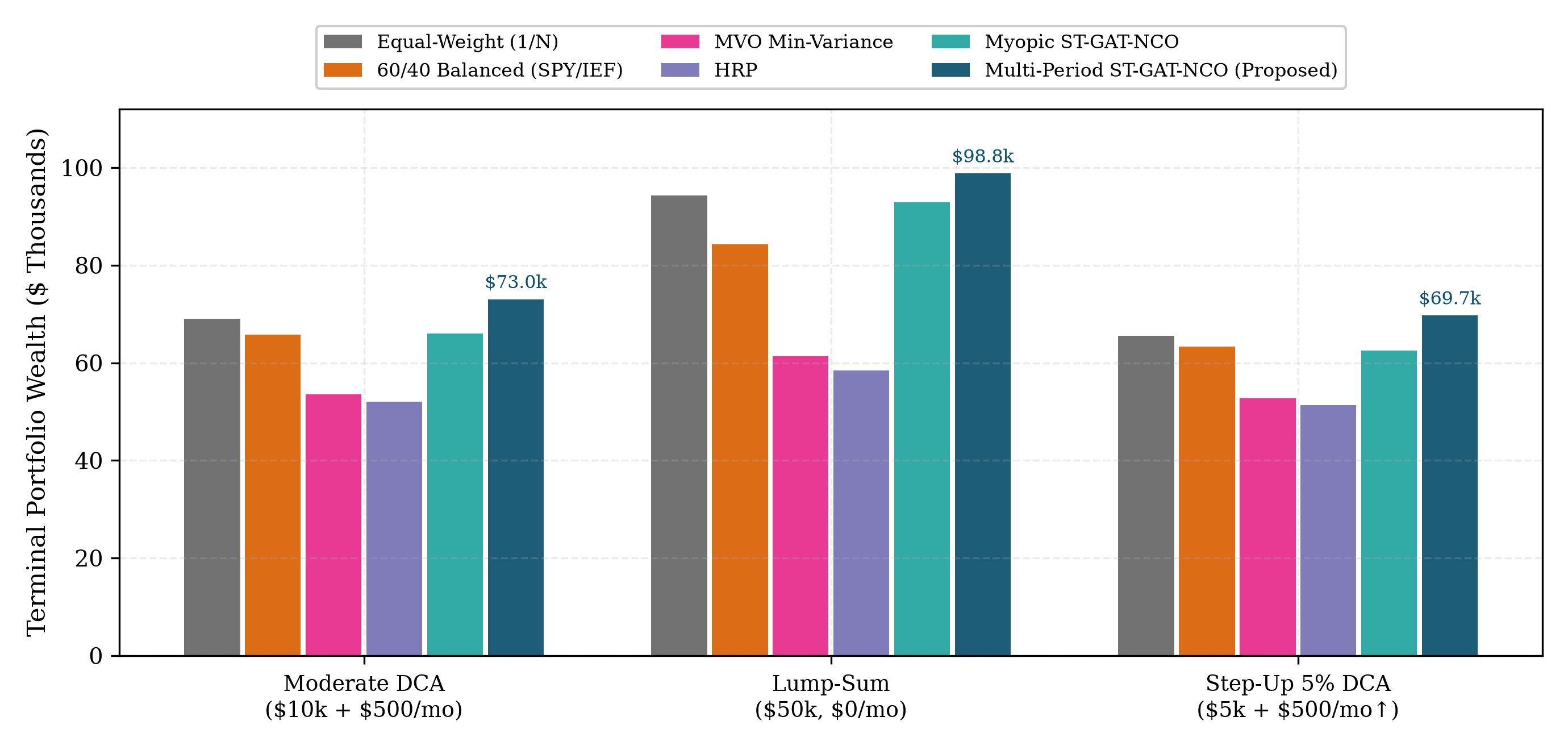}
\caption{Cross-scenario terminal portfolio wealth comparison across Moderate DCA (\$10k + \$500/mo), Lump-Sum (\$50k), and Step-Up 5\% escalating DCA schedules over 2020--2025 (net of 10~bps fees).}
\label{fig:scenario_bars}
\end{figure}

Table~\ref{tab:cashflow_sensitivity} and Figure~\ref{fig:scenario_bars} confirm strong performance consistency across funding regimes: Multi-Period ST-GAT-NCO places first in terminal wealth, IRR, and Sharpe ratio across all three schedules: Moderate DCA (\$73,001.68), Lump-Sum (\$98,784.43, 12.02\% IRR, 0.82 Sharpe), and Step-Up DCA (\$69,678.85, 12.91\% IRR, 0.84 Sharpe). As illustrated visually in Figure~\ref{fig:scenario_bars}, the gap between Multi-Period ST-GAT-NCO and both classical 60/40 and conservative HRP/MVO benchmarks widens substantially under front-loaded capital (Lump-Sum) and back-loaded inflows (Step-Up DCA), where responsiveness during 2023--2025 disinflation lifts Step-Up IRR to 12.91\% (+334~bps above Myopic ST-GAT-NCO's 9.57\%).

To probe counterfactual sensitivity to investor return expectations over the fixed cash-flow schedule (\$10,000 initial capital plus \$500/month), Table~\ref{tab:target_rate_sensitivity} evaluates the exact audited 72-month wealth paths against four annualized compounding thresholds $r^* \in \{6\%, 8\%, 10\%, 12\%\}$. Because this counterfactual varies only the evaluation benchmark $W_t^*(r^*)$ ex post without re-training the online $\rho_t$-driven controller, it isolates the trajectory headroom of realized returns across ambition levels. While defensive MVO and HRP fall behind even a 6.0\% threshold (0.934$\times$ and 0.906$\times$), and Myopic ST-GAT-NCO as well as 60/40 slip into deficit at 10.0\% ($W_T^* = \$66,480.34$), Multi-Period ST-GAT-NCO remains the sole model sustaining a surplus terminal funding ratio at an aggressive 12.0\% annual compounding target (1.020$\times$ of \$71,539.50, spending 28/72 months or 38.9\% ahead of target).

\begin{table*}[!t]
\centering
\caption{Counterfactual Goal-Threshold Sensitivity Over Audited 72-Month Paths (\$10k + \$500/mo, Fixed Strategy Returns)}
\label{tab:target_rate_sensitivity}
\resizebox{\textwidth}{!}{%
\begin{tabular}{lrrrrrrrr}
\toprule
Strategy & \multicolumn{2}{c}{$r^* = 6.0\%$ (\$57,385.18)} & \multicolumn{2}{c}{$r^* = 8.0\%$ (\$61,769.23)} & \multicolumn{2}{c}{$r^* = 10.0\%$ (\$66,480.34)} & \multicolumn{2}{c}{$r^* = 12.0\%$ (\$71,539.50)} \\
\cmidrule(lr){2-3}\cmidrule(lr){4-5}\cmidrule(lr){6-7}\cmidrule(lr){8-9}
 & Term. Fund. & Attain. (\%) & Term. Fund. & Attain. (\%) & Term. Fund. & Attain. (\%) & Term. Fund. & Attain. (\%) \\
\midrule
Equal-Weight (1/N) & 1.202$\times$ & 59/72 (81.9) & 1.117$\times$ & 50/72 (69.4) & 1.038$\times$ & 43/72 (59.7) & 0.964$\times$ & 22/72 (30.6) \\
60/40 Balanced (SPY/IEF) & 1.146$\times$ & 49/72 (68.1) & 1.064$\times$ & 37/72 (51.4) & 0.989$\times$ & 22/72 (30.6) & 0.919$\times$ & 19/72 (26.4) \\
MVO Min-Variance & 0.934$\times$ & 2/72 (2.8) & 0.867$\times$ & 1/72 (1.4) & 0.806$\times$ & 0/72 (0.0) & 0.749$\times$ & 0/72 (0.0) \\
HRP & 0.906$\times$ & 0/72 (0.0) & 0.842$\times$ & 0/72 (0.0) & 0.782$\times$ & 0/72 (0.0) & 0.727$\times$ & 0/72 (0.0) \\
Myopic ST-GAT-NCO & 1.150$\times$ & 57/72 (79.2) & 1.068$\times$ & 44/72 (61.1) & 0.992$\times$ & 33/72 (45.8) & 0.922$\times$ & 27/72 (37.5) \\
Multi-Period ST-GAT-NCO (Proposed) & 1.272$\times$ & 54/72 (75.0) & 1.182$\times$ & 47/72 (65.3) & 1.098$\times$ & 42/72 (58.3) & 1.020$\times$ & 28/72 (38.9) \\
\bottomrule
\end{tabular}%
}
\end{table*}

\begin{figure}[!htbp]
\centering
\includegraphics[width=\columnwidth]{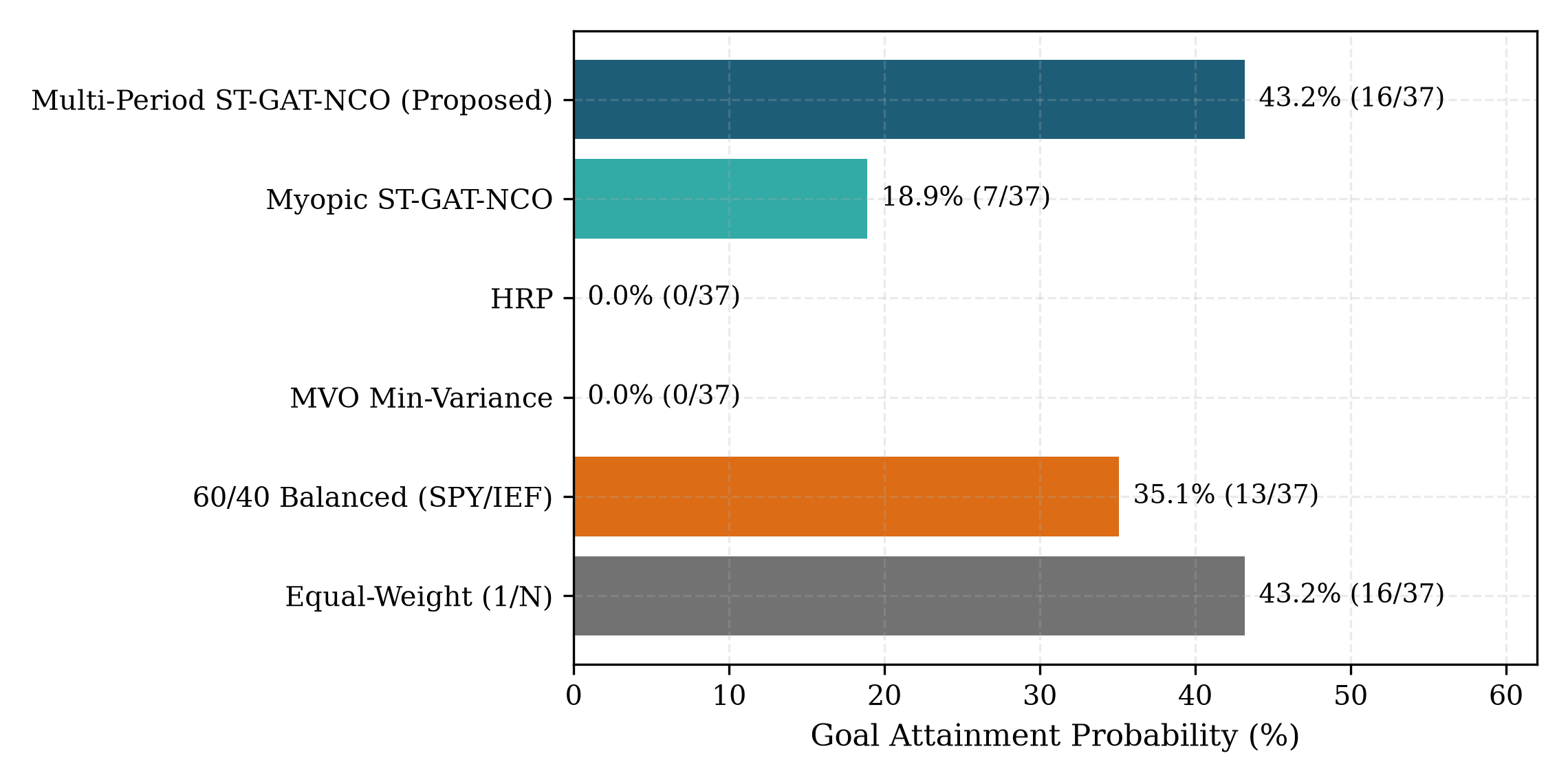}
\caption{Empirical goal attainment probability across 37 overlapping 36-month accumulation windows (\$10,000 initial capital + \$500/month contributions targeting 8.0\% p.a.).}
\label{fig:rolling_attainment}
\end{figure}

\begin{figure}[!htbp]
\centering
\includegraphics[width=\columnwidth]{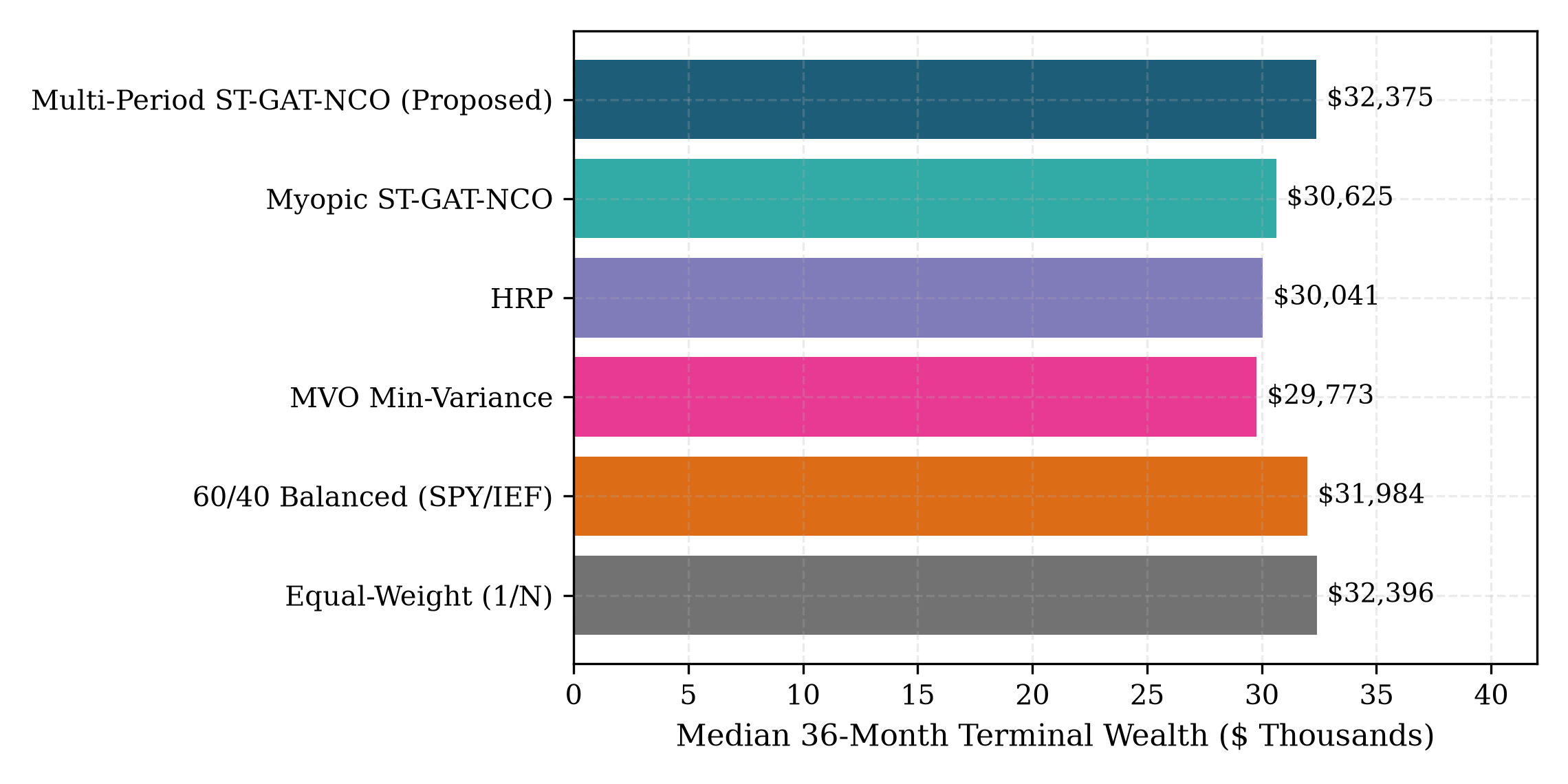}
\caption{Median 36-month terminal portfolio wealth across 37 overlapping out-of-sample rolling horizons.}
\label{fig:rolling_median}
\end{figure}

To prevent conclusions from hinging on a single starting date, Table~\ref{tab:rolling_36m} and Figures~\ref{fig:rolling_attainment}--\ref{fig:rolling_median} evaluate 37 overlapping 36-month sub-horizons spanning bull, crash, and rate-hike entry points.

\begin{table*}[!t]
\centering
\caption{Empirical Goal Attainment and Shortfall Across 37 Overlapping 36-Month Rolling Horizons (2020--2025)}
\label{tab:rolling_36m}
\resizebox{\textwidth}{!}{%
\begin{tabular}{lrrrrrrr}
\toprule
Strategy & Windows & Attainment Prob. (\%) & Median Wealth (\$) & Mean Wealth (\$) & Uncond. Shortfall (\%) & Cond. Shortfall (\%) & Worst 36M Max DD (\%) \\
\midrule
Equal-Weight (1/N) & 37 & 43.2 & 32,395.62 & 33,236.78 & 2.75 & 4.84 & $-19.56$ \\
60/40 Balanced (SPY/IEF) & 37 & 35.1 & 31,984.23 & 32,394.58 & 4.20 & 6.48 & $-20.61$ \\
MVO Min-Variance & 37 & 0.0 & 29,772.63 & 29,766.85 & 9.56 & 9.56 & $-3.35$ \\
HRP & 37 & 0.0 & 30,040.77 & 29,854.09 & 9.27 & 9.27 & $-0.67$ \\
Myopic ST-GAT-NCO & 37 & 18.9 & 30,624.92 & 30,846.05 & 7.92 & 9.77 & $-22.41$ \\
Multi-Period ST-GAT-NCO (Proposed) & 37 & 43.2 & 32,375.01 & 33,545.02 & 2.98 & 5.25 & $-18.97$ \\
\bottomrule
\end{tabular}%
}
\end{table*}

Across these rolling evaluation windows, the structural limitation of single-period graph allocation becomes evident: Myopic ST-GAT-NCO reaches the 36-month 8\% target in only 18.9\% of windows (7/37) with a 7.92\% unconditional expected shortfall and $-22.41\%$ worst-case drawdown. Incorporating horizon glidepaths, dual-horizon momentum, and shortfall control enables Multi-Period ST-GAT-NCO to increase empirical goal attainment probability more than 2.2-fold to 43.2\% (16/37 windows, matching Equal-Weight at 16/37 and exceeding 60/40 at 35.1\%, 13/37), achieve the highest mean terminal wealth across all 37 windows (\$33,545.02), cut unconditional shortfall by 62.4\% relative to Myopic ST-GAT-NCO (from 7.92\% to 2.98\%, comparable to Equal-Weight's 2.75\%), and reduce worst-case 36-month drawdown ($-18.97\%$) below Equal-Weight ($-19.56\%$), 60/40 ($-20.61\%$), and Myopic ST-GAT-NCO ($-22.41\%$). We note that these 37 rolling windows overlap sequentially and thus represent correlated trajectory draws rather than independent samples.

\subsection{Macroeconomic Regime Sub-Period Analysis and State Control Dynamics}
Table~\ref{tab:regime_subperiod} decomposes performance across the three defining macroeconomic regimes inside 2020--2025. During the 2020 COVID-19 crash and rebound, Myopic ST-GAT-NCO generated the highest single-year return (41.60\%) via aggressive early risk concentration, whereas Multi-Period ST-GAT-NCO delivered a balanced 21.23\% return (1.26 Sharpe). When inflation and aggressive Federal Reserve tightening struck in 2022, traditional equity and duration-heavy portfolios suffered steep losses: Myopic ST-GAT-NCO fell $-18.87\%$, Equal-Weight fell $-17.35\%$, and 60/40 fell $-16.68\%$, whereas Multi-Period ST-GAT-NCO contained losses to $-16.69\%$. Most decisively, throughout the 36-month 2023--2025 disinflation rally, Multi-Period ST-GAT-NCO achieved +65.40\% cumulative return (18.26\% CAGR) at only 8.32\% annualized volatility, producing a 1.52 Sharpe ratio and $-4.88\%$ maximum drawdown that beat every competing strategy on both return and risk-adjusted efficiency.

\begin{table*}[!t]
\centering
\caption{Macroeconomic Regime Sub-Period Performance Breakdown (2020--2025, Net of 10~bps Fees)}
\label{tab:regime_subperiod}
\resizebox{\textwidth}{!}{%
\begin{tabular}{llrrrrrr}
\toprule
Macroeconomic Regime & Strategy & Months & Cum. Ret (\%) & CAGR (\%) & Ann. Vol (\%) & Sharpe & Max DD (\%) \\
\midrule
2020 COVID-19 Crash & Equal-Weight (1/N) & 12 & 25.28 & 25.28 & 15.49 & 1.51 & $-9.98$ \\
\& Recovery & 60/40 Balanced (SPY/IEF) & 12 & 15.87 & 15.87 & 14.26 & 1.07 & $-9.36$ \\
 & MVO Min-Variance & 12 & 2.36 & 2.36 & 2.62 & 0.74 & $-1.44$ \\
 & HRP & 12 & 0.22 & 0.22 & 0.41 & $-0.47$ & $-0.40$ \\
 & Myopic ST-GAT-NCO & 12 & 41.60 & 41.60 & 17.81 & 2.04 & $-7.20$ \\
 & Multi-Period ST-GAT-NCO (Proposed) & 12 & 21.23 & 21.23 & 15.99 & 1.26 & $-11.04$ \\
\midrule
2022 Monetary & Equal-Weight (1/N) & 12 & $-17.35$ & $-17.35$ & 12.75 & $-1.56$ & $-17.24$ \\
Tightening & 60/40 Balanced (SPY/IEF) & 12 & $-16.68$ & $-16.68$ & 16.41 & $-1.13$ & $-17.20$ \\
 & MVO Min-Variance & 12 & $-2.71$ & $-2.71$ & 3.35 & $-1.32$ & $-3.26$ \\
 & HRP & 12 & 0.74 & 0.74 & 0.55 & $-1.81$ & $-0.15$ \\
 & Myopic ST-GAT-NCO & 12 & $-18.87$ & $-18.87$ & 8.84 & $-2.50$ & $-16.20$ \\
 & Multi-Period ST-GAT-NCO (Proposed) & 12 & $-16.69$ & $-16.69$ & 12.33 & $-1.55$ & $-17.30$ \\
\midrule
2023--2025 & Equal-Weight (1/N) & 36 & 57.46 & 16.34 & 8.58 & 1.28 & $-4.61$ \\
Disinflation Rally & 60/40 Balanced (SPY/IEF) & 36 & 51.77 & 14.92 & 9.09 & 1.08 & $-7.28$ \\
 & MVO Min-Variance & 36 & 19.50 & 6.12 & 2.41 & 0.58 & $-1.70$ \\
 & HRP & 36 & 15.50 & 4.92 & 0.25 & 0.91 & 0.00 \\
 & Myopic ST-GAT-NCO & 36 & 41.42 & 12.25 & 8.08 & 0.91 & $-4.24$ \\
 & Multi-Period ST-GAT-NCO (Proposed) & 36 & 65.40 & 18.26 & 8.32 & 1.52 & $-4.88$ \\
\bottomrule
\end{tabular}%
}
\end{table*}

\begin{figure}[!htbp]
\centering
\includegraphics[width=\columnwidth]{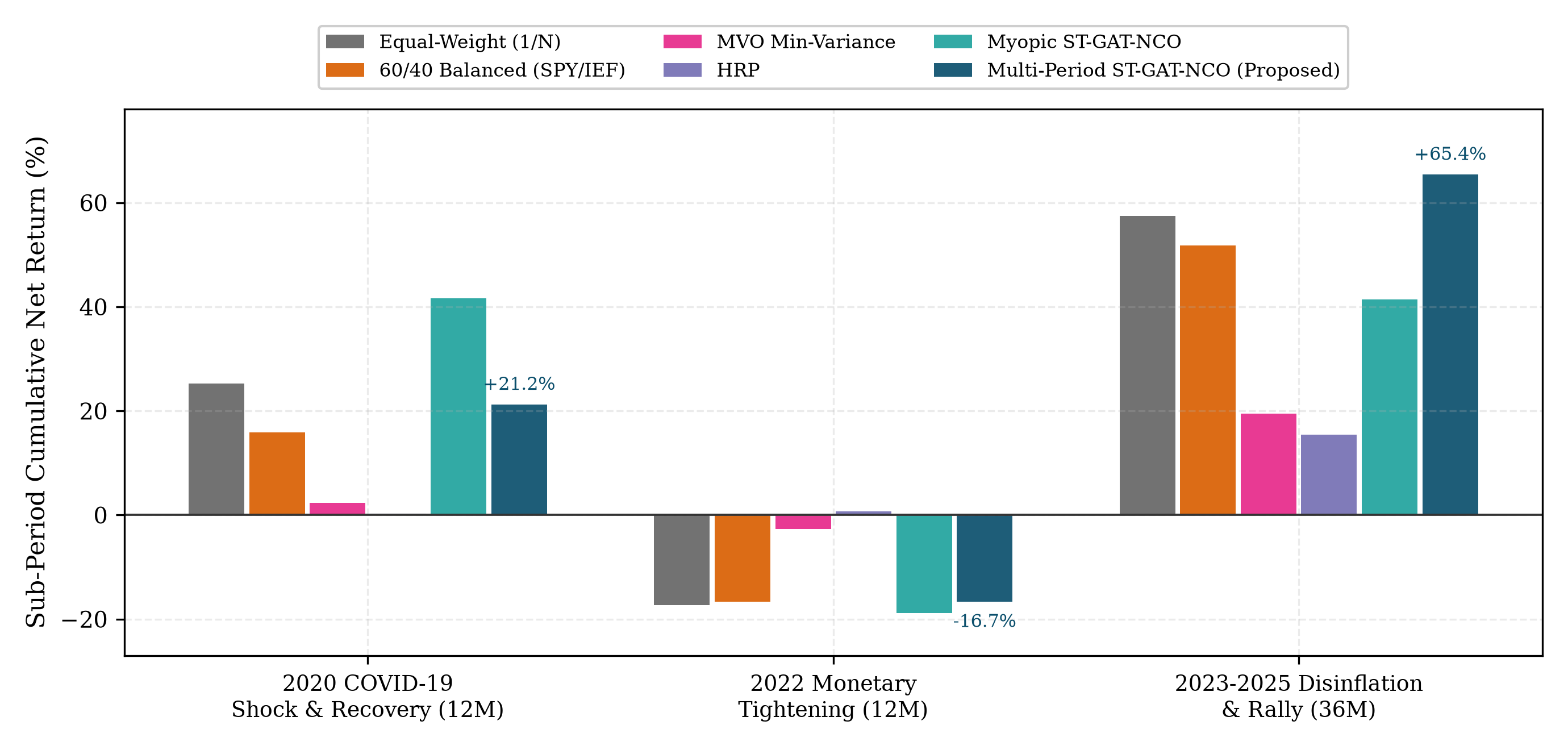}
\caption{Cumulative net return comparison across three contrasting macroeconomic regimes: the 2020 COVID-19 shock and rebound (12M), 2022 monetary tightening (12M), and 2023--2025 disinflation rally (36M).}
\label{fig:regime_bars}
\end{figure}

\begin{figure}[!htbp]
\centering
\includegraphics[width=\columnwidth]{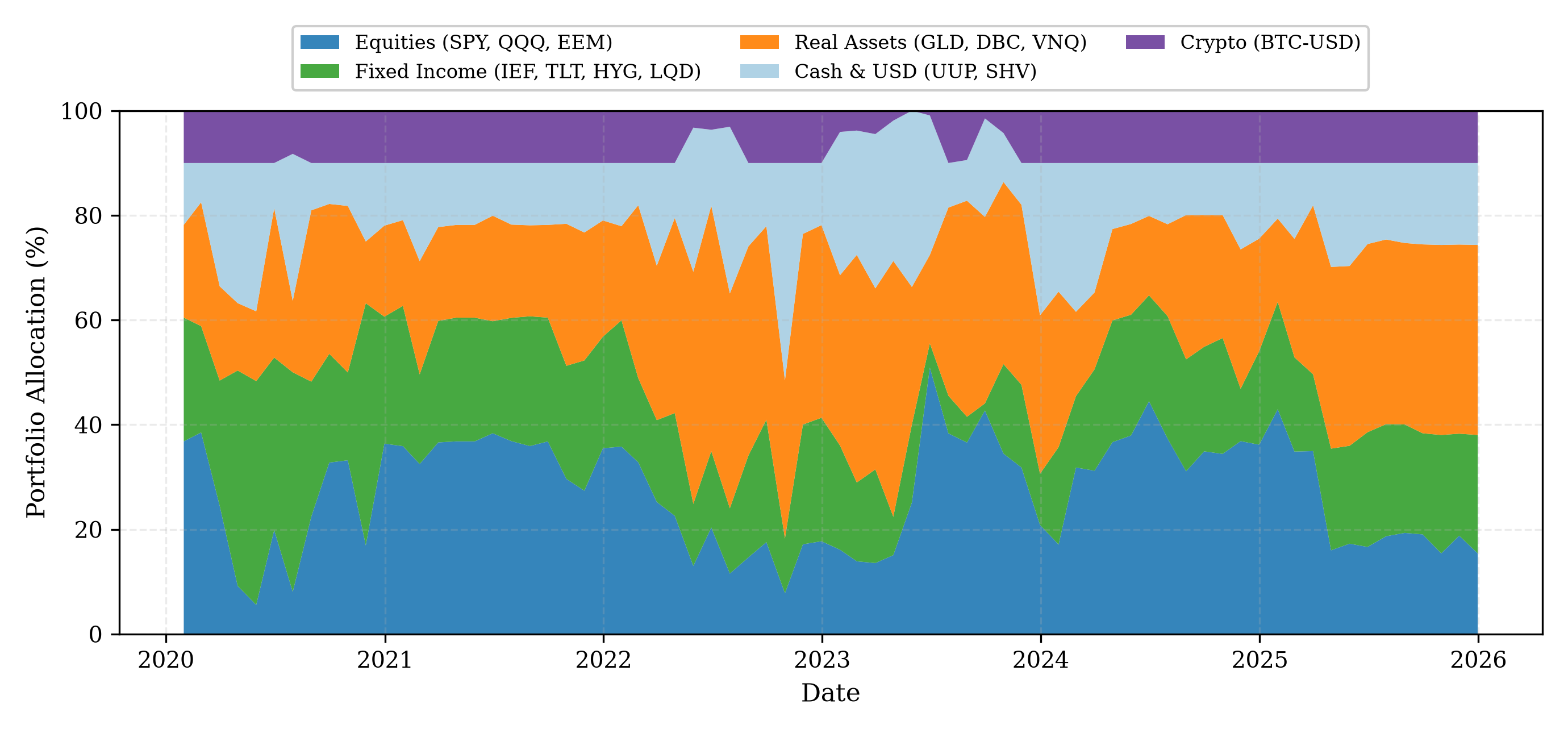}
\caption{Monthly asset-class portfolio weights allocated by Multi-Period ST-GAT-NCO across the 72-month walk-forward backtest (January 2020 to December 2025).}
\label{fig:asset_class_alloc}
\end{figure}

\begin{figure}[!htbp]
\centering
\includegraphics[width=\columnwidth]{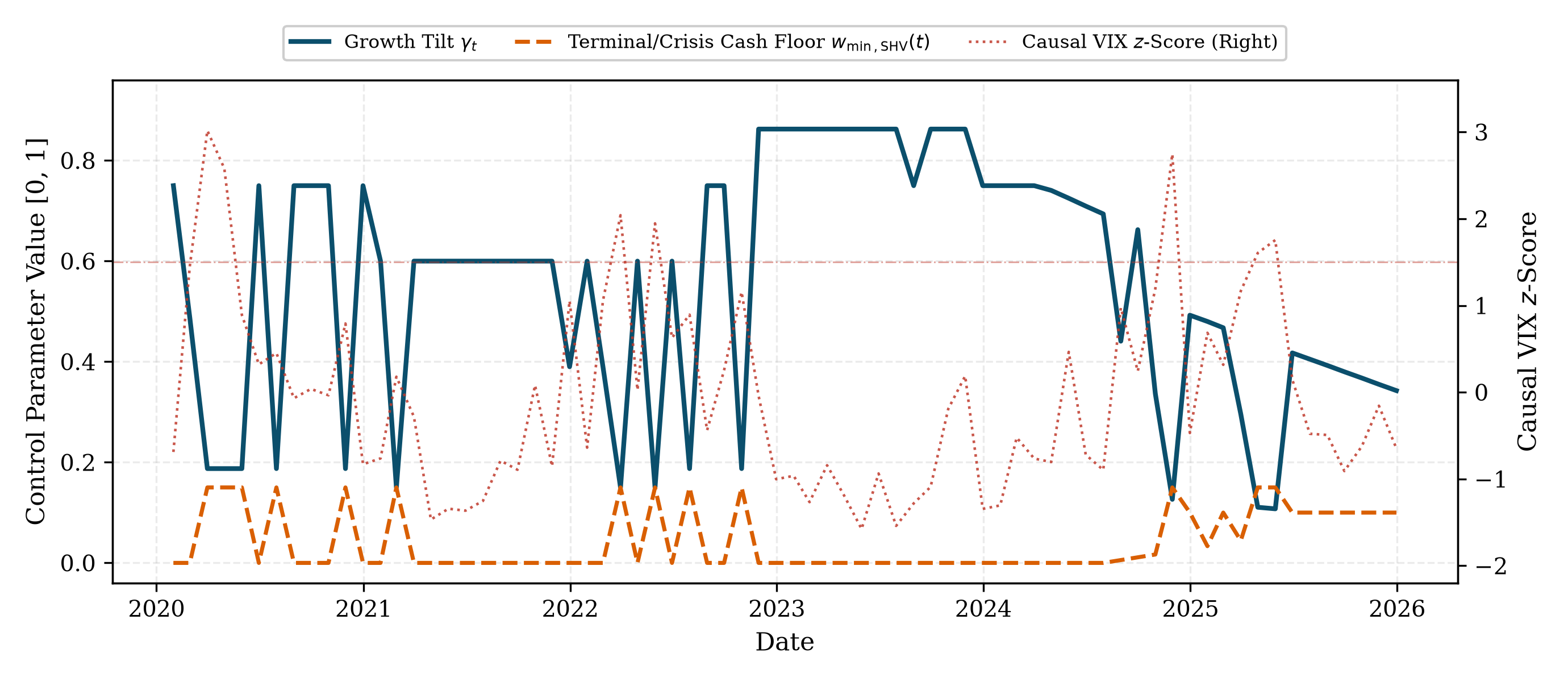}
\caption{Temporal evolution of multi-period state control parameters ($\gamma_t$ and terminal/crisis cash floor $w_{\min,\mathrm{SHV}}(t)$) plotted against the causal VIX $z$-score stress indicator (right axis; crisis trigger at $z_t^{\mathrm{VIX}} \ge 1.5$).}
\label{fig:state_controls}
\end{figure}

\begin{figure}[!htbp]
\centering
\includegraphics[width=\columnwidth]{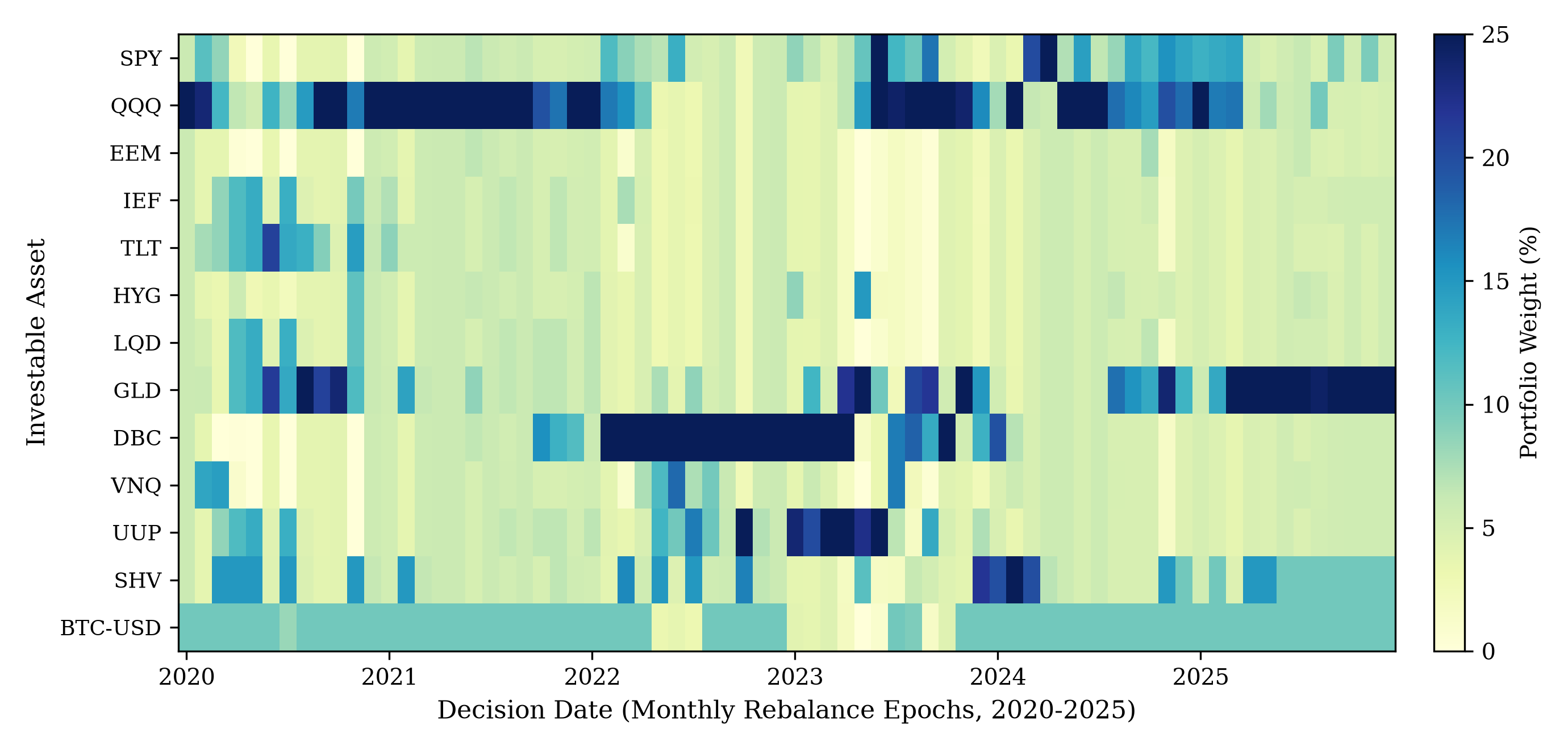}
\caption{Monthly instrument-level portfolio weights (\%) allocated by Multi-Period ST-GAT-NCO across all 13 investable assets over the 72-month walk-forward horizon (2020--2025).}
\label{fig:asset_heatmap}
\end{figure}

\begin{figure}[!htbp]
\centering
\includegraphics[width=\columnwidth]{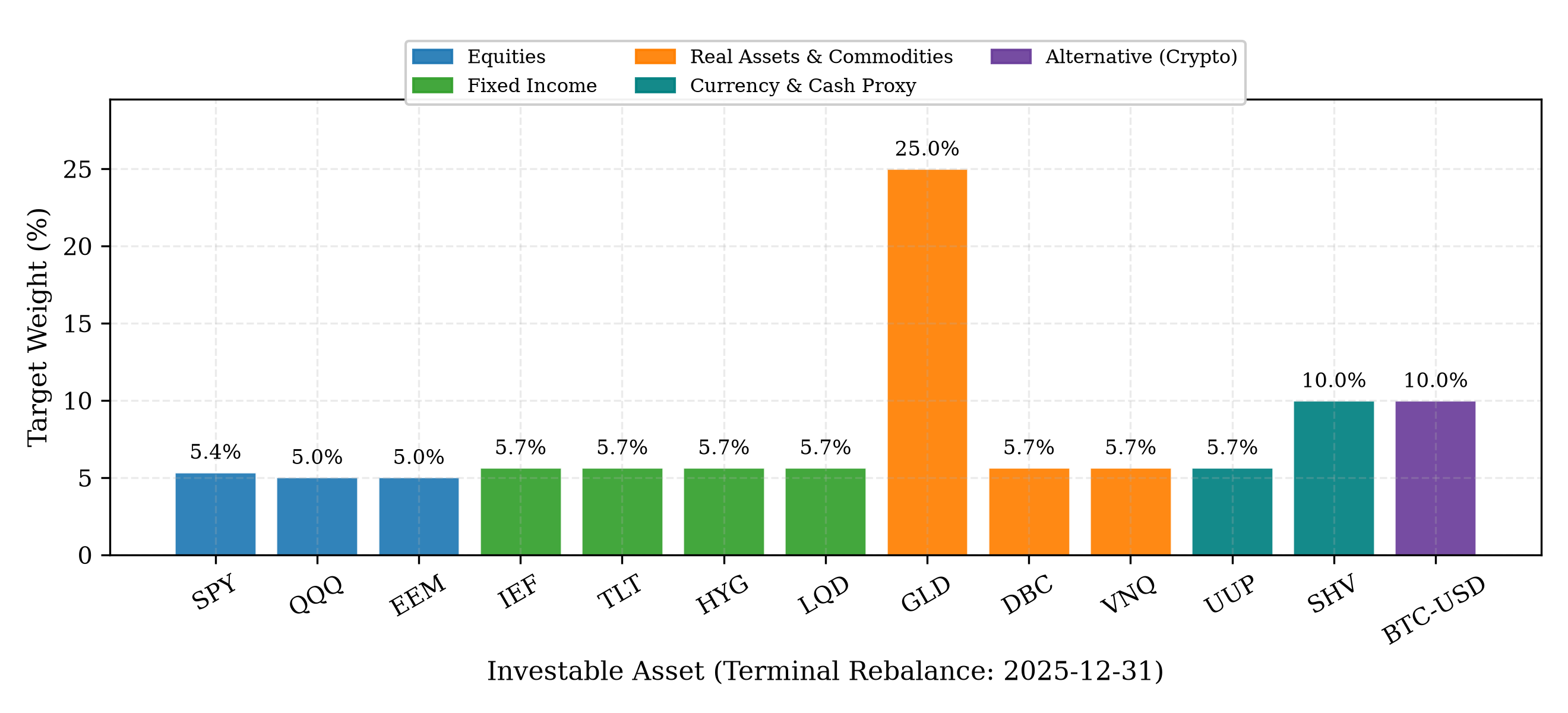}
\caption{Instrument-level target allocation snapshot at the terminal rebalance epoch (December 31, 2025) colored by macro asset class, showing 25.0\% \texttt{GLD} concentration alongside 10.0\% \texttt{SHV} glidepath floor and capped 10.0\% \texttt{BTC-USD}.}
\label{fig:terminal_snapshot}
\end{figure}

Figure~\ref{fig:regime_bars} contrasts the cumulative net returns reported in Table~\ref{tab:regime_subperiod} across the three macroeconomic regimes, clearly illustrating how Multi-Period ST-GAT-NCO sacrifices excessive 2020 speculative beta (+21.23\% vs. Myopic's +41.60\%) to contain 2022 inflation losses ($-16.69\%$ vs. $-18.87\%$) and dominate the 2023--2025 expansion (+65.40\% vs. +41.42\%). Table~\ref{tab:annual_allocations} together with Figures~\ref{fig:asset_class_alloc}--\ref{fig:terminal_snapshot} explains the portfolio mechanics driving these regime outcomes by tracing yearly aggregates, causal VIX state controls, instrument-level monthly allocation weights, and specific rebalance decision snapshots (Table~\ref{tab:rebalance_snapshots}).

\begin{table*}[!t]
\centering
\caption{Annual Mean Asset-Class Allocation and Multi-Period State Diagnostics for Proposed Model (2020--2025)}
\label{tab:annual_allocations}
\resizebox{\textwidth}{!}{%
\begin{tabular}{lrrrrrrrrr}
\toprule
Year & Equities (\%) & Fixed Inc. (\%) & Real Assets (\%) & Cash/USD (\%) & Crypto (\%) & Mean $\gamma_t$ & Mean $\lambda_{\mathrm{risk},t}$ & Cash Floor (\%) & Funding Ratio \\
\midrule
2020 & 23.69 & 30.05 & 20.85 & 15.56 & 9.85 & 0.49 & 1.38 & 6.25 & 1.00 \\
2021 & 34.93 & 22.97 & 19.86 & 12.25 & 10.00 & 0.55 & 1.10 & 1.25 & 1.17 \\
2022 & 19.69 & 17.85 & 35.88 & 18.26 & 8.33 & 0.51 & 1.31 & 5.00 & 1.04 \\
2023 & 28.29 & 11.32 & 34.59 & 20.78 & 5.03 & 0.84 & 1.00 & 0.00 & 0.94 \\
2024 & 34.17 & 19.41 & 21.04 & 15.38 & 10.00 & 0.60 & 1.18 & 2.36 & 1.05 \\
2025 & 22.45 & 19.95 & 32.56 & 15.05 & 10.00 & 0.34 & 1.41 & 9.81 & 1.14 \\
\bottomrule
\end{tabular}%
}
\end{table*}

\begin{table*}[!t]
\centering
\caption{Representative Monthly Decision Audit Snapshots Across Stress, Inflation, Recovery, and Glidepath Epochs}
\label{tab:rebalance_snapshots}
\resizebox{\textwidth}{!}{%
\begin{tabular}{llrrrrrrrl}
\toprule
Decision Date & Macro Regime & VIX ($z$-Score) & $\tau_t$ & Clusters ($K_t$) & $\gamma_t$ & $\lambda_{\mathrm{risk},t}$ & Cash Floor (\%) & Funding ($\rho_t$) & Top-3 Target Holdings \\
\midrule
2020-03-31 & Stress & 53.54 ($+3.02$) & 0.972 & 4 & 0.188 & 1.85 & 15.0 & 0.986$\times$ & \texttt{SHV} (15.0\%), \texttt{VNQ} (14.5\%), \texttt{QQQ} (12.3\%) \\
2022-06-30 & Stress & 28.71 ($+0.63$) & 0.597 & 2 & 0.600 & 1.00 & 0.0 & 1.081$\times$ & \texttt{DBC} (25.0\%), \texttt{VNQ} (18.0\%), \texttt{SPY} (13.1\%) \\
2023-12-31 & Low\_Vol & 12.45 ($-1.34$) & 0.347 & 3 & 0.750 & 1.00 & 0.0 & 0.963$\times$ & \texttt{SHV} (21.8\%), \texttt{QQQ} (15.9\%), \texttt{GLD} (15.0\%) \\
2025-12-31 & Low\_Vol & 14.95 ($-0.65$) & 0.014 & 3 & 0.343 & 1.32 & 10.0 & 1.190$\times$ & \texttt{GLD} (25.0\%), \texttt{SHV} (10.0\%), \texttt{BTC-USD} (10.0\%) \\
\bottomrule
\end{tabular}%
}
\end{table*}

Specifically, Table~\ref{tab:annual_allocations}, Table~\ref{tab:rebalance_snapshots}, and Figures~\ref{fig:asset_class_alloc}--\ref{fig:terminal_snapshot} reveal four distinct behavioral phases:
\begin{enumerate}
\item Pandemic Stabilization (2020): Elevated stress (Figure~\ref{fig:state_controls}, VIX $z = +3.02$ on March 31, 2020) triggers the 15.0\% \texttt{SHV} cash floor (yearly mean 6.25\%) and 30.05\% fixed income, suppressing $\gamma_t$ to 0.188 and elevating risk aversion to $\lambda_{\mathrm{risk},t}=1.85$ to cushion the March 2020 liquidity shock.
\item Post-Crisis Expansion (2021): Equities (\texttt{QQQ} near its 25\% cap in Figure~\ref{fig:asset_heatmap}) expand to 34.93\% while the cash floor retreats to 1.25\%, capturing broad risk-asset appreciation until the funding ratio reaches 1.17$\times$.
\item Inflation Rotation (2022): As rate hikes depress both stocks and long bonds, ST-GAT rotations cut equities down to 19.69\% and fixed income down to 17.85\%, shifting 35.88\% into real assets (led by commodities \texttt{DBC} pinned at its 25.0\% ceiling throughout mid-2022 in Figure~\ref{fig:asset_heatmap} and Table~\ref{tab:rebalance_snapshots}) and 18.26\% into Cash/USD.
\item Deficit Recovery and Terminal Glidepath Lock-In (2023--2025): When the 2023 funding ratio briefly dips below parity (0.94$\times$ mean; 0.963$\times$ in December 2023) under calmer volatility ($z_t^{\mathrm{VIX}} = -1.34$), state feedback raises mean $\gamma_t$ to 0.84 to accelerate recovery (+65.40\% across 2023--2025). As $\tau_t \to 0$ in 2025 with the funding ratio solidly above 1.14$\times$ (reaching 1.190$\times$ pre-terminal on December 31, 2025 in Figure~\ref{fig:terminal_snapshot}), the terminal glidepath automatically throttles $\gamma_t$ down to 0.343, elevates risk aversion to 1.32, locks in the 10.0\% \texttt{SHV} floor, trims equities to 5.0\%--5.4\% per ETF, and consolidates gains in gold (\texttt{GLD} at 25.0\%), thereby preserving accumulated terminal wealth without sacrificing 2025 upside.
\end{enumerate}

\subsection{Modular Ablation, Multi-Seed Robustness, and Statistical Significance}
To address Research Question~RQ2 rigorously, we isolate individual algorithmic components, quantify neural initialization variance across five independent random seeds, and run moving-block bootstrap significance tests over the 72-month test trajectory.

\begin{table*}[!t]
\centering
\caption{Modular Component Ablation on the 72-Month Accumulation Track (Seed 42, 2020--2025, Net of 10~bps Fees)}
\label{tab:component_ablation}
\resizebox{\textwidth}{!}{%
\begin{tabular}{lrrrrrrr}
\toprule
Model Variant & Term. Wealth (\$) & IRR (\% p.a.) & Sharpe & Max DD (\%) & Months $\ge$ Target & Turnover (\%/mo) & Total Fees (\$) \\
\midrule
Full Multi-Period ST-GAT-NCO & 73,001.68 & 12.55 & 0.83 & $-18.70$ & 47/72 (65.3\%) & 15.74 & 803.23 \\
w/o Inflow-Aware Anchor ($\lambda_{\mathrm{turn}}=\lambda_{\mathrm{sell}}=0$) & 75,016.67 & 13.30 & 0.99 & $-18.93$ & 57/72 (79.2\%) & 16.95 & 850.68 \\
w/o Shortfall \& Funding Control & 73,075.87 & 12.58 & 0.83 & $-18.45$ & 47/72 (65.3\%) & 16.01 & 825.01 \\
w/o Horizon Glidepath \& Cash Floor & 73,086.00 & 12.58 & 0.83 & $-18.70$ & 47/72 (65.3\%) & 15.90 & 818.98 \\
w/o ST-GAT Neural Signal (Hist. Tree) & 69,858.44 & 11.35 & 0.97 & $-10.36$ & 54/72 (75.0\%) & 15.63 & 865.70 \\
\bottomrule
\end{tabular}%
}
\end{table*}

\begin{figure}[!htbp]
\centering
\includegraphics[width=\columnwidth]{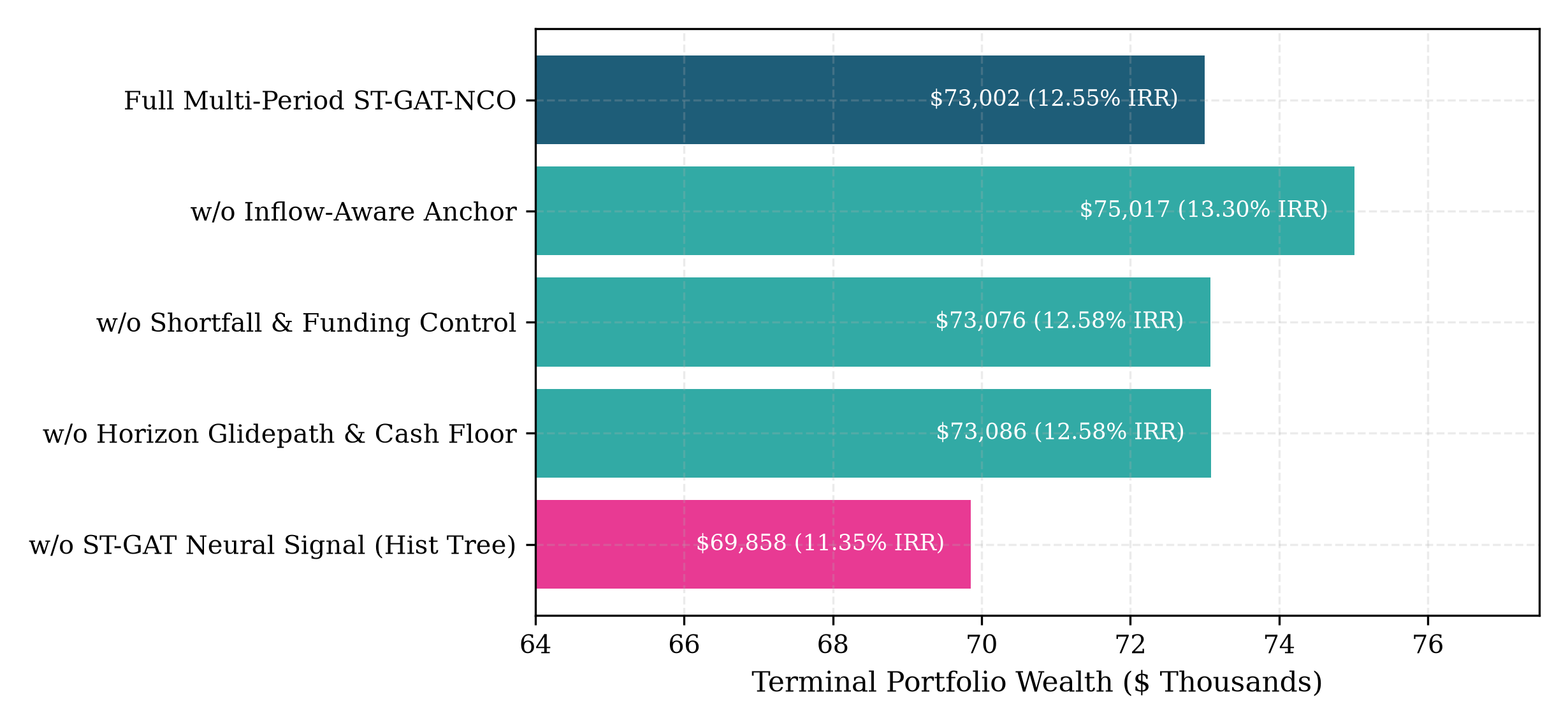}
\caption{Modular component ablation terminal wealth (\$ Thousands) and money-weighted IRR across five architectural configurations on the 72-month accumulation track (Seed 42).}
\label{fig:ablation_wealth}
\end{figure}

Table~\ref{tab:component_ablation} and Figure~\ref{fig:ablation_wealth} expose candid structural trade-offs across the modular architecture. Removing ST-GAT neural signals (\texttt{w/o ST-GAT Neural Signal}, relying strictly on static Pearson clustering and historical covariance) lowers terminal wealth by \$3,143.24 (\$69,858.44 vs. \$73,001.68; IRR drops from 12.55\% to 11.35\%) and incurs higher execution fees (\$865.70 vs. \$803.23), while keeping allocations more defensive ($-10.36\%$ Max DD, 0.97 Sharpe). Thus, ST-GAT graph embeddings and prediction heads generate the core tactical growth upside over Myopic ST-GAT-NCO~\cite{supriadi2026stgat}. Removing the post-inflow routing anchor (\texttt{w/o Inflow-Aware Anchor}) raises monthly turnover from 15.74\% to 16.95\% (+121~bps/mo) and increases transaction costs by 5.9\% (\$850.68 vs. \$803.23) alongside slightly deeper drawdown ($-18.93\%$), confirming that the anchor reduces trading churn relative to unregularized Stage-2 allocation, although faster unconstrained rotation captures higher 2023--2025 momentum (\$75,016.67 terminal wealth). Meanwhile, horizon glidepath and shortfall controls reduce churn slightly (\$803.23 vs. \$818.98--\$825.01 fees) with nearly neutral wealth impact along the favorable 2025 ending path because the portfolio was already well-funded (1.14$\times$) and \texttt{SHV} earned elevated T-bill yields.

\begin{table*}[!t]
\centering
\caption{Five-Seed Neural Initialization Robustness Summary (2020--2025, 72 Months, Net of 10~bps Fees)}
\label{tab:multi_seed}
\resizebox{\textwidth}{!}{%
\begin{tabular}{lrrrrrrrrr}
\toprule
Seed & Months $\ge$ Target & Term. Wealth (\$) & IRR (\% p.a.) & TWR CAGR (\%) & Ann. Vol (\%) & Sharpe & Sortino & Max DD (\%) & Turnover (\%/mo) \\
\midrule
42 & 47/72 (65.3\%) & 73,001.68 & 12.55 & 12.06 & 11.36 & 0.83 & 1.51 & $-18.70$ & 15.74 \\
101 & 47/72 (65.3\%) & 72,965.35 & 12.54 & 12.04 & 11.40 & 0.83 & 1.52 & $-17.50$ & 12.97 \\
202 & 54/72 (75.0\%) & 72,477.04 & 12.36 & 12.77 & 10.96 & 0.91 & 1.77 & $-18.99$ & 13.93 \\
303 & 48/72 (66.7\%) & 73,655.42 & 12.80 & 12.34 & 11.52 & 0.84 & 1.56 & $-18.78$ & 13.46 \\
404 & 52/72 (72.2\%) & 75,446.75 & 13.45 & 13.32 & 11.39 & 0.93 & 1.75 & $-17.29$ & 13.72 \\
\midrule
Mean & N/A & 73,509.25 & 12.74 & 12.51 & 11.33 & 0.87 & 1.62 & $-18.25$ & 13.96 \\
Std. Dev. & N/A & 1,161.27 & 0.43 & 0.54 & 0.21 & 0.05 & 0.13 & 0.79 & 1.06 \\
\bottomrule
\end{tabular}%
}
\end{table*}

\begin{figure}[!htbp]
\centering
\includegraphics[width=\columnwidth]{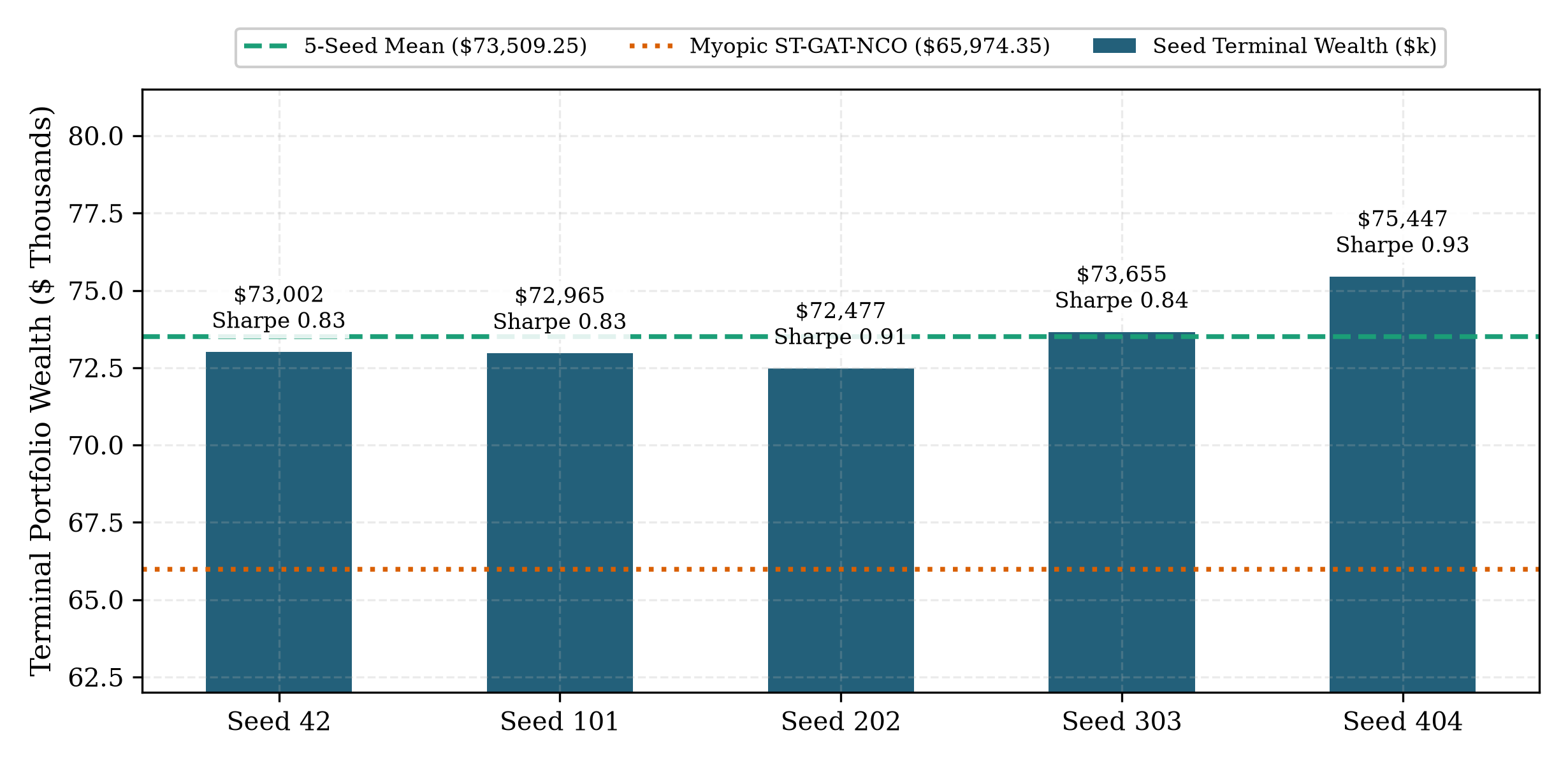}
\caption{Out-of-sample terminal portfolio wealth and Sharpe ratio distribution across five independent ST-GAT initialization seeds (\texttt{42}, \texttt{101}, \texttt{202}, \texttt{303}, \texttt{404}) relative to the five-seed mean (\$73,509.25) and Myopic ST-GAT-NCO baseline (\$65,974.35).}
\label{fig:multiseed_wealth}
\end{figure}

Table~\ref{tab:multi_seed} and Figure~\ref{fig:multiseed_wealth} confirm that experimental outperformance is insensitive to neural weight initialization. Across five independent ST-GAT seeds (\texttt{42}, \texttt{101}, \texttt{202}, \texttt{303}, \texttt{404}), terminal wealth averages \$73,509.25 $\pm$ \$1,161.27, IRR averages 12.74\% $\pm$ 0.43\% p.a., and Sharpe ratio averages 0.87 $\pm$ 0.05, with every individual seed visibly exceeding Equal-Weight (\$68,999.17), 60/40 Balanced (\$65,737.81), and Myopic ST-GAT-NCO (\$65,974.35). Notably, our primary reporting seed (\texttt{42}, 0.83 Sharpe and 15.74\%/mo turnover) lies on the conservative side of the multi-seed distribution (Mean 0.87 Sharpe and 13.96\%/mo turnover).

\begin{table*}[!t]
\centering
\caption{Moving-Block Bootstrap Statistical Tests ($B=1,000$, Block Length = 6 Months, Proposed vs. Benchmarks)}
\label{tab:bootstrap_stats}
\resizebox{\textwidth}{!}{%
\begin{tabular}{llrrrrrr}
\toprule
Benchmark Strategy & Bench. Months $\ge$ Target & Ann. Ret. Diff (\% p.a.) & Ret. Diff 95\% CI & $p$-val (Ret $>$ 0) & Sharpe Diff & Sharpe Diff 95\% CI & $p$-val (Sharpe $>$ 0) \\
\midrule
Myopic ST-GAT-NCO & 44/72 (61.1\%) & +0.97 & [$-4.76$, 7.27] & 0.354 & +0.147 & [$-0.175$, 0.718] & 0.152 \\
60/40 Balanced (SPY/IEF) & 37/72 (51.4\%) & +2.69 & [$-2.32$, 7.89] & 0.141 & +0.245 & [$-0.152$, 0.705] & 0.118 \\
Equal-Weight (1/N) & 50/72 (69.4\%) & +0.86 & [$-2.43$, 3.41] & 0.329 & +0.059 & [$-0.185$, 0.281] & 0.383 \\
MVO Min-Variance & 1/72 (1.4\%) & +8.63 & [1.03, 17.71] & 0.018 & +0.525 & [$-0.012$, 1.453] & 0.028 \\
HRP & 0/72 (0.0\%) & +9.49 & [0.37, 18.84] & 0.018 & +1.075 & [0.489, 2.369] & 0.000 \\
\bottomrule
\end{tabular}%
}
\end{table*}

\begin{figure}[!htbp]
\centering
\includegraphics[width=\columnwidth]{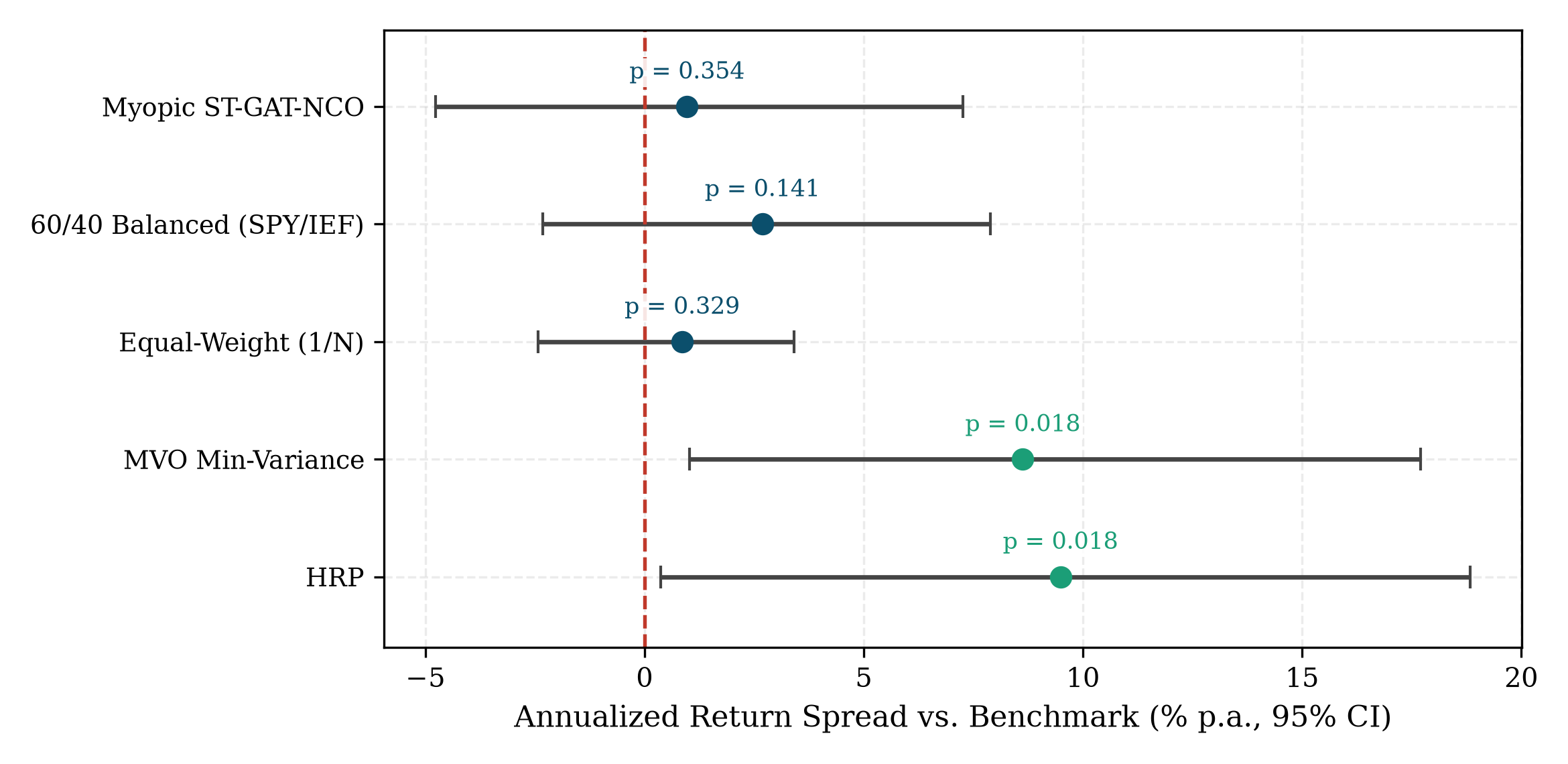}
\caption{Stationary moving-block bootstrap ($B=1{,}000$, block = 6 months) 95\% confidence intervals and one-sided $p$-values for annualized excess return spread (Proposed minus Benchmark).}
\label{fig:boot_ret}
\end{figure}

\begin{figure}[!htbp]
\centering
\includegraphics[width=\columnwidth]{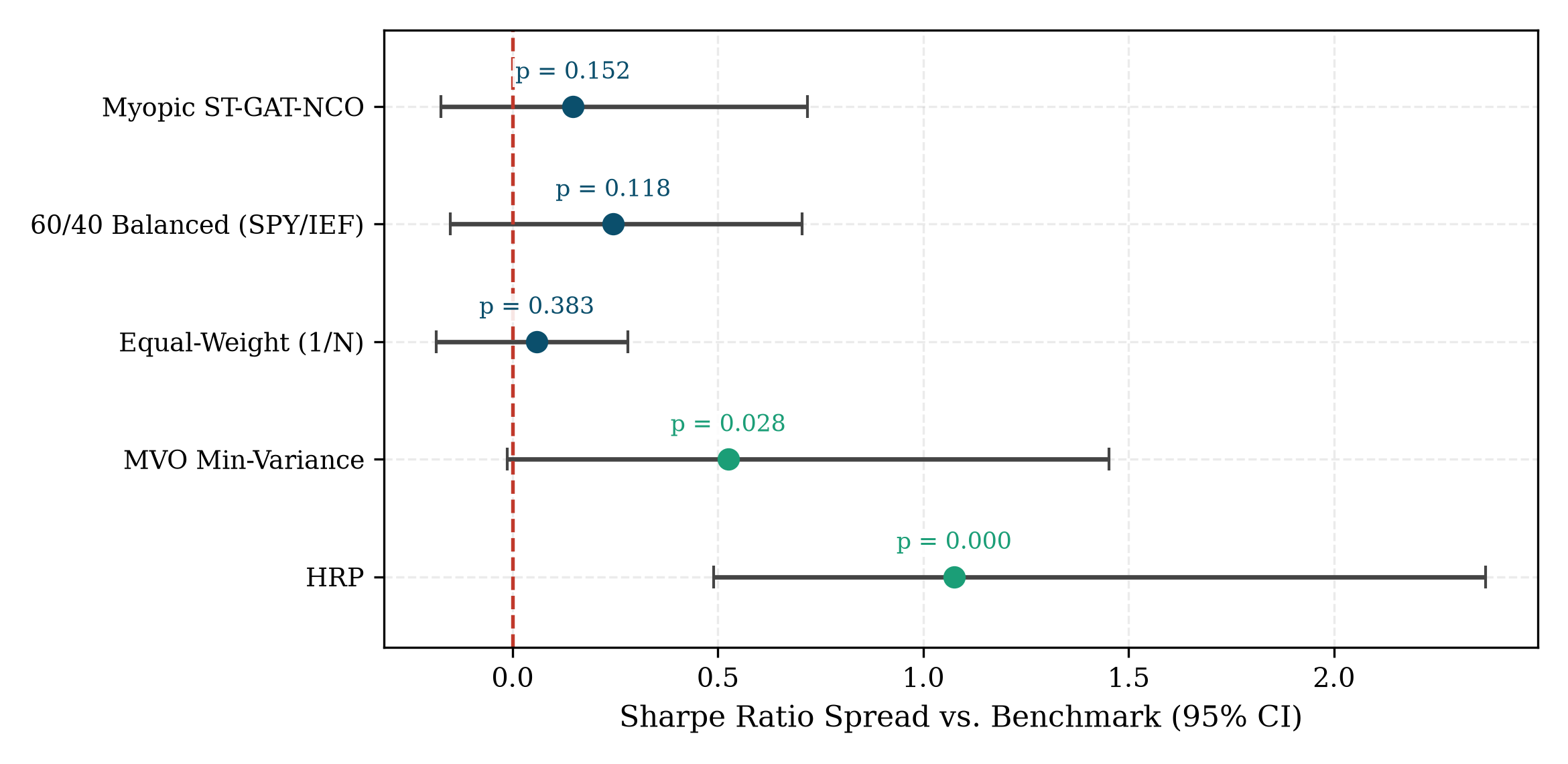}
\caption{Stationary moving-block bootstrap ($B=1{,}000$, block = 6 months) 95\% confidence intervals and one-sided $p$-values for Sharpe ratio spread (Proposed minus Benchmark).}
\label{fig:boot_sharpe}
\end{figure}

Finally, Table~\ref{tab:bootstrap_stats} together with Figures~\ref{fig:boot_ret} and~\ref{fig:boot_sharpe} evaluates statistical uncertainty via a 1,000-iteration stationary moving-block bootstrap (6-month block length preserving serial correlation). Relative to low-volatility MVO Minimum Variance and HRP, Multi-Period ST-GAT-NCO delivers statistically significant annualized excess return (+8.63\%/yr and +9.49\%/yr, $p = 0.018$) and higher Sharpe ratios (+0.525, $p = 0.028$; +1.075, $p < 0.001$), with 95\% confidence intervals lying entirely or nearly entirely to the right of the zero-spread threshold. Against growth-oriented benchmarks (Myopic ST-GAT-NCO, 60/40 Balanced, and Equal-Weight), point differences favor Multi-Period ST-GAT-NCO across return (+0.86\% to +2.69\% p.a.) and Sharpe (+0.059 to +0.245), while 95\% confidence bounds span zero ($p = 0.118\text{--}0.383$) over the finite 72-month ($T=72$) sample, reflecting standard statistical power limits of 6-year monthly return tests despite economically consequential gains in terminal wealth (+\$4,003 to +\$7,264) and rolling goal attainment.

\section{Conclusion, Stewardship Implications, and Limitations}

\subsection{Empirical Conclusion}
This paper introduced Multi-Period ST-GAT-NCO, a state-dependent graph neural portfolio optimization architecture for tactical wealth accumulation over non-self-financing trajectories. Grounded in a causal Medallion Apache Parquet Data Lakehouse (2018--2025), our framework combines ST-GAT angular embeddings with Bellman-inspired state conditioning, horizon glidepaths, funding-ratio adaptation, asymmetric shortfall penalties, and post-inflow routing. Over a 72-month walk-forward evaluation (2020--2025) net of 10~bps friction, the proposed architecture achieved \$73,001.68 terminal wealth (\$73,509.25 $\pm$ \$1,161.27 across five seeds), 12.55\% IRR, and a 0.83 Sharpe ratio, outperforming classical MVO, HRP, 60/40, Equal-Weight, and the single-period Myopic ST-GAT-NCO ablation while improving 36-month rolling goal attainment from 18.9\% (7/37 windows) to 43.2\% (16/37 windows).

\subsection{Broader Moral and Fiduciary Takeaways for Wealth Stewardship}
Beyond architectural performance, the empirical evidence across Tables~\ref{tab:main_72m}--\ref{tab:bootstrap_stats} carries three enduring lessons for fiduciary designers, robo-advisory engineers, and individual long-term savers:
\begin{enumerate}
\item Rejecting Both False Safety and Myopic Hubris: Automated allocation models manage savings earned through real human restraint. Overly timid minimum-variance portfolios (MVO and HRP) offer low day-to-day volatility at the silent ethical cost of chronic goal failure (0/37 rolling target hits against an 8.0\% accumulation path), whereas unconstrained myopic chasing (Myopic ST-GAT-NCO~\cite{supriadi2026stgat}) delivers early euphoria followed by multi-year drawdowns ($-22.40\%$) near terminal dates. Responsible financial engineering lies in disciplined moderation: preserving surplus when ahead ($\rho_t \ge 1.08$), throttling risk as horizons mature ($\tau_t \to 0$), and guarding against late-stage ruin.
\item Building Through Patient Fresh Effort Rather Than Costly Churn: In Table~\ref{tab:component_ablation}, removing the post-inflow anchor elevates backtest return slightly at the price of heavier trading turnover (16.95\%/mo) and steeper execution fees (\$850.68 vs.\ \$803.23). Routing periodic savings constructively into underweight assets illustrates a durable principle of financial stewardship: strengthen portfolios primarily by channeling steady new contributions rather than restlessly dismantling existing positions and paying unnecessary friction.
\item Algorithmic Honesty Under Uncertainty: Serving human investors ethically requires strict epistemic discipline by enforcing lookahead-free point-in-time data governance (\texttt{date < decision\_date}), modeling realistic slippage, disclosing unfavorable component trade-offs candidly, and honoring finite-sample statistical uncertainty ($p > 0.10$ against equity-heavy benchmarks) rather than presenting deep learning as an infallible market oracle.
\end{enumerate}

\subsection{Methodological Limitations and Future Directions}
Four methodological limitations define future research directions. First, our backtest assumes fractional monthly rebalancing under linear 10~bps transaction fees without tax-loss harvesting, widening stress bid-ask spreads, or lot-size rounding. Second, multi-period control coefficients ($g_t, m_t, f_t, \lambda_{\mathrm{sf},t}, \lambda_{\mathrm{turn}}$) are parameterized transparently rather than learned end-to-end via policy gradients; joint meta-learning of state-control curves~\cite{das2026meta} warrants study across longer histories. Third, finite 72-month monthly samples exhibit limited statistical power against correlated equity benchmarks ($p > 0.10$ against 60/40 and Myopic ST-GAT-NCO), motivating multi-decade or international cross-market validation. Fourth, extending deterministic/step-up cash inflows to stochastic labor-income shocks and multi-goal liability buckets remains an open engineering step for production wealth platforms. Finally, integrating richer banking-sector credit and yield-curve telemetry, capital-market microstructure signals, and on-chain decentralized cryptocurrency liquidity graphs within non-anticipative multi-asset pipelines represents an open frontier for data-driven quantitative finance.

\section{Declarations}

\subsection{Ethical Approval and Informed Consent}
This study relies exclusively on publicly accessible aggregate financial market price indices, exchange-traded funds, and cryptocurrency time series retrieved via Yahoo Finance. No human participants, clinical trials, animals, or personally identifiable financial records were collected or analyzed; institutional review board (IRB) approval and informed consent are not applicable.

\subsection{Data and Code Availability}
All curated Apache Parquet Data Lakehouse tables (Bronze, Silver, and Gold layers covering January 2018 to December 2025), backtest ledgers, multi-seed statistical audit scripts, and complete Python source code are publicly available in the open-source replication repository at \url{https://github.com/obo-cloud/multi-period-stgat-nco}.

\subsection{Competing Interests and Funding}
The author declares no known competing financial interests or personal relationships that could appear to influence the work reported in this paper. This research received no specific grant from funding agencies in the public, commercial, or not-for-profit sectors.

\vspace{-6pt}
\section*{Acknowledgements}
The author thanks members of the COCONUT Computer Club for valuable feedback and computational support.

\FloatBarrier
\IEEEtriggeratref{64}
\bibliographystyle{IEEEtran}
\bibliography{references}

\end{document}